\documentclass[11pt,a4paper]{article}
\usepackage[margin=2.5cm]{geometry}
\usepackage[T1]{fontenc}
\usepackage[utf8]{inputenc}
\usepackage{lmodern,amsmath,amssymb,amsthm,booktabs,graphicx,xcolor}
\usepackage[authoryear,round]{natbib}
\usepackage{hyperref}
\usepackage{microtype}
\usepackage{xurl}
\usepackage{placeins,needspace}

\usepackage{authblk}
\newtheorem{proposition}{Proposition}
\newtheorem{theorem}{Theorem}
\newtheorem{lemma}{Lemma}

\newcommand{\E}{\mathbb E}
\newcommand{\Pp}{\mathbb P}
\newcommand{\R}{\mathbb R}
\newcommand{\N}{\mathcal N}
\DeclareMathOperator{\Cov}{Cov}
\DeclareMathOperator{\Var}{Var}
\DeclareMathOperator{\diag}{diag}

\DeclareMathOperator{\Imop}{Im}
\graphicspath{{figures/}}
\hypersetup{colorlinks=true,linkcolor=black,urlcolor=blue!75!black,citecolor=black,
  pdftitle={Smooth finite-dimensional Gaussian approximations of option prices under no-arbitrage constraints: recovering risk-neutral distributions},
  pdfkeywords={constrained Gaussian processes, B-splines, option prices, risk-neutral density, no-arbitrage, kriging}}
\title{Smooth finite-dimensional Gaussian approximations of option prices under no-arbitrage constraints: recovering risk-neutral distributions}

\author{Djibril Gueye}
\affil{\small{QUANTLABS, Rainbow Partners Group, 92200 Neuilly-sur-Seine, France}}

\begin{document}
\maketitle

\begin{abstract}
{We investigate the recovery of risk-neutral distributions from European option prices by finite-dimensional Gaussian process (GP) regression under no-arbitrage constraints. Using tensor-product cubic B-splines, we construct smooth approximations of option price surfaces for which the financial constraints can be enforced through linear inequalities on the spline coefficients. We consider two Gaussian prior constructions based on exact collocation and energy restriction. For Matérn-5/2 collocation on uniform meshes, we establish convergence of the conditioned laws and show that the two prior constructions need not be asymptotically equivalent before conditioning on the financial constraints. Synthetic experiments assess the recovery of price derivatives, and a market-data study illustrates price prediction and the inferred distributions. Comparisons with roughness-penalized splines allow us to distinguish the contribution of the spline representation from that of the Gaussian prior. The resulting truncated Gaussian posterior provides uncertainty quantification for option prices and their derivatives, while the synthetic experiments highlight the challenges of uncertainty calibration in density recovery.}
\end{abstract}
\noindent Keywords: constrained Gaussian processes; B-splines; option prices; risk-neutral density; no-arbitrage; kriging.\par
\section{Introduction}
{The reconstruction of risk-neutral distributions from European option prices is central to the inference of market-implied quantities. By the Breeden--Litzenberger formula \citep{breeden1978}, these distributions can be recovered from the strike derivatives of call prices. This inverse problem is particularly sensitive to observation noise, as a satisfactory interpolation of prices need not yield a satisfactory approximation of their derivatives. We are interested in a construction that combines no-arbitrage interpolation of noisy prices with the recovery of smooth risk-neutral densities and the quantification of the associated uncertainty.}

{\citet{maatouk2017} and \citet{lopez2018} develop finite-dimensional approximations of Gaussian processes (GPs) for which shape constraints can be enforced by a finite set of inequalities. \citet{cousin2016} exploit this property for the arbitrage-free interpolation of financial term structures. \citet{chataigner2021} apply the same principle to option price surfaces and the extraction of local volatility. In the latter construction, the approximation relies on piecewise-linear basis functions. Its second strike derivative is therefore an atomic measure rather than an ordinary density, and the computation of the derivatives entering the Dupire formula requires a further numerical differentiation step. This motivates the introduction of smoother basis functions in the price-based GP approach.}

{Spline-based reconstruction of option prices and risk-neutral distributions has been investigated from several perspectives. \citet{aitsahalia2003} incorporate shape restrictions into nonparametric option price estimation. \citet{monteiro2008,monteiro2011} use splines to reconstruct nonnegative risk-neutral densities and density surfaces, \citet{lee2014} combines spline distribution functions with power tails, and \citet{fengler2015} derive no-arbitrage conditions on the coefficients of a tensor-product B-spline representation of option prices. These approaches motivate our choice of cubic B-splines as a means of retaining the linear structure of the financial constraints while obtaining continuous second strike derivatives.}

{In the GP literature, inequality constraints can also be incorporated through derivative information \citep{riihimaki2010,agrell2019}. Financial applications of GP surrogates include the pricing of Bermudan options \citep{ludkovski2018}, the computation of Greeks by differentiation of GP predictors \citep{ludkovskisaporito2021}, and the use of pricing-equation information \citep{hainaut2024}; see also \citet{ludkovski2023} and \citet{ludkovskirisk2025}. Adaptive constructions and error bounds for constrained approximations are developed by \citet{bachoc2022} and \citet{grammontB2025}, respectively. \citet{grammontM2025} study the equivalence between constrained optimal smoothing and Bayesian MAP estimation. Our convergence result concerns entire conditioned laws in a topology controlling price derivatives, rather than only the MAP. In our setting, we seek an approximation whose financial constraints hold between observation sites and whose posterior can be propagated directly to the price derivatives.}

{In this paper, we extend the price-based GP construction of \citet{chataigner2021} to tensor-product cubic B-splines. We derive a coefficient polyhedron for the financial constraints and study two Gaussian constructions, based on exact collocation and restriction of the Gaussian energy to the spline space. The convergence of the conditioned collocation laws and a counterexample for the energy construction are established in Sections 3 and 4. The numerical study in Sections 5--7 examines the recovery of price derivatives, the respective roles of the basis and the prior, market interpolation and posterior uncertainty.}

\section{Financial constraints and spline representation}
{We denote by $T$ the maturity, by $K$ the contractual strike, by $S_0$ the initial underlying price, and by $C(T,K)$ the time-zero price of the European call with maturity $T$ and strike $K$. Expectations pertaining to pricing are taken under the risk-neutral measure $\mathbb Q$.}
{Throughout the paper we consider European options on a nonnegative underlying $S$ with deterministic discount and dividend factors $D_r(T)$ and $D_q(T)$. We assume that the normalized underlying $X_T=S_T/F_T$, where $F_T=S_0D_q(T)/D_r(T)$, is a martingale of mean one under the pricing measure. We denote by $c$ and $p$ the normalized call and put prices, respectively, so that}
\begin{equation}
 c(T,x)=\frac{C(T,F_Tx)}{S_0D_q(T)}=\E[(X_T-x)^+],\qquad p(T,x)=c(T,x)+x-1.
\end{equation}
{Here $x=K/F_T$ is the normalized strike. Throughout, subscripts denote partial derivatives, with $c_T=\partial_Tc$, $c_x=\partial_xc$ and $c_{xx}=\partial_{xx}c$. The maturity derivative is taken at fixed $x$, and endpoint derivatives are one-sided.}
Where the marginal law admits a density, the Breeden--Litzenberger identities \citep{breeden1978} give
\begin{equation}
 F_X(T,x)=1+c_x(T,x),\quad f_X(T,x)=c_{xx}(T,x),\quad f_{S_T}(K)=F_T^{-1}f_X(T,K/F_T).
\end{equation}
{Here $F_X$ and $f_X$ are the cumulative distribution function (CDF) and risk-neutral density (RND) of $X_T$, respectively, and $f_{S_T}$ is the density of $S_T$. In contractual strike coordinates, $C_K(T,K)=D_r(T)c_x(T,K/F_T)$ and $C_{KK}(T,K)=D_r(T)c_{xx}(T,K/F_T)/F_T$.}
{For a marginal law with atoms, the distribution function in (2) is expressed in terms of the right strike derivative. In order to construct the approximation, we consider the rectangle $\mathcal D=[T_0,T_1]\times[0,L]$. We take $L=3$, which allows for a cubic reference mean satisfying all five boundary conditions of the Gaussian prior, as detailed in Section 3.1. We extend the call price by $1-x$ to the left of zero and by zero to the right of $L$. The latter extension restricts the reconstructed marginal law to have compact support, whereas the synthetic models considered in Section 5 have unbounded support. The support of the SPX market law is unknown.}

{Finite density reconstruction domains also arise in \citet{monteiro2008,monteiro2011} and \citet{zhou2024}, whereas \citet{monnier2013} allows for a remaining right tail.}

\begin{proposition}
Suppose $c$ is continuously differentiable in maturity and twice continuously differentiable in strike on $\mathcal D$, with
\[
 c_T\geq0,\quad c_{xx}\geq0,\quad c(T,0)=1,\quad c_x(T,0)=-1,\quad c(T,L)=c_x(T,L)=0.
\]
Then the marginals defined by (2) have nonnegative densities of unit mass and unit first moment. They increase in convex order as maturity increases.
\end{proposition}
\begin{proof}
{
Fix $T$ and set $f_T(x)=c_{xx}(T,x)$ on $[0,L]$. By convexity, $f_T\geq0$ and $c_x(T,\cdot)$ is nondecreasing. Integrating $f_T=c_{xx}(T,\cdot)$ and using the boundary conditions, we obtain
\[
 \int_0^L f_T(u)\,du=c_x(T,L)-c_x(T,0)=1.
\]
Integration by parts, using the endpoint values and slopes, yields
\[
 \int_0^L u f_T(u)\,du=[u c_x(T,u)]_0^L-\int_0^L c_x(T,u)\,du
 =0-c(T,L)+c(T,0)=1.
\]
Consequently $\mu_T(du)=f_T(u)\,du$ on $[0,L]$ is a probability measure with mean one. Integrating $c_{xx}$ twice from the right endpoint gives
\[
 c_x(T,x)=-\int_x^L f_T(u)\,du,\qquad
 c(T,x)=-\int_x^L c_x(T,v)\,dv
       =\int_x^L(u-x)f_T(u)\,du.
\]
Thus $c$ is precisely the call transform of $\mu_T$, and $1+c_x(T,x)=\mu_T([0,x])$. For $T\leq U$, integrating $c_T\geq0$ gives $c(U,x)-c(T,x)=\int_T^U c_T(t,x)\,dt\geq0$ for $x\in[0,L]$. The inequality extends to all real strikes by the common affine and zero extensions. To see why this implies convex order, first take a convex piecewise-linear function on $[0,L]$ and write it as an affine function plus a finite nonnegative linear combination of $(u-k)^+$. The affine part has the same expectation under both measures, while the call terms are ordered. Every finite convex function on $\mathbb R$ is uniformly approximable on $[0,L]$ by its piecewise-linear interpolants. Passing to the limit proves $\mu_T\preceq_{\rm cx}\mu_U$.
}
\end{proof}
{Proposition 1 ensures static no-arbitrage on the maturity interval under consideration. By \citet{kellerer1972}, this family of marginal laws, increasing in convex order, admits a compatible martingale on $[T_0,T_1]$. The martingale need not be unique. We do not specify its dynamics or impose calibration at time zero.}

{To approximate the price surface, let $(B_i)_i$ and $(N_j)_j$ be open cubic B-spline bases in maturity and strike, with simple interior knots. We consider the finite-dimensional process}
\begin{equation}
 c_M(T,x)=\sum_{i=1}^{n_T}\sum_{j=1}^{n_K}a_{ij}B_i(T)N_j(x),\qquad \mathbf a=a_0+E\xi,\quad\xi\in\R^M.
\end{equation}
{The vector $\mathbf a=(a_{11},\ldots,a_{1n_K},a_{21},\ldots,a_{n_Tn_K})^\top$ collects the spline coefficients, with the strike index varying fastest (row-wise vectorization), $a_0$ contains the fixed boundary coefficients (and zeros in the free coordinates), and $E$ embeds the free vector $\xi$ into the full array. The price derivatives are obtained analytically by differentiating the spline basis functions.}
{In each temporal row of the coefficient array, we fix the first two strike coefficients to $1$ and $1-u_4/3$, where $u_4$ is the first strictly positive knot (zero-based indexing), and the last three coefficients to zero. This enforces the boundary conditions in Proposition 1 together with $c_{xx}(T,L)=0$. The vector $\xi$ in (3) thus consists of the $M=n_T(n_K-5)$ free coefficients.}

{For a knot vector $u$ and degree $r\geq1$, the Greville abscissae are $\gamma_j=r^{-1}\sum_{k=1}^{r}u_{j+k}$. For the corresponding B-spline basis $(N_{j,r})_j$, affine reproduction gives $\sum_j\gamma_jN_{j,r}(x)=x$ \citep[Chapter IX]{deboor2001}. We use these sites for collocation and for the analysis of the derivative coefficients.}

For the same knot vector and degree, let $D_{u,r}$ denote the derivative coefficient matrix, with entries given by the standard B-spline differentiation formula \citep{deboor2001}
\[
 (D_{u,r}\mathbf a)_j=\frac{r(a_{j+1}-a_j)}{u_{j+r+1}-u_{j+1}}.
\]
Because the reduced bases are nonnegative and form a partition of unity, the following conditions are sufficient for the required derivative inequalities throughout $\mathcal D$.
\begin{equation}
 (D_T\otimes I)\mathbf a\geq0,\qquad (I\otimes D_K^{(2)})\mathbf a\geq0,\qquad D_K^{(2)}=D_{\widetilde u,2}D_{u,3}.
\end{equation}
{Here $D_T$ and $D_K^{(2)}$ are the first maturity and second normalized-strike derivative coefficient matrices, respectively, with $\widetilde u$ obtained from $u$ by removing its first and last entries. The identity factors in (4) have dimensions $n_K$ and $n_T$, respectively, under this vectorization. The inequalities are componentwise.}
{The inequalities (4) define a polyhedron $\mathcal C_M=\{\xi:G_M\xi\geq h_M\}$ in the free coordinates, after checking and removing identically zero rows. They are sufficient for no-arbitrage, but need not hold for every admissible spline. For comparison, the piecewise-linear (hat) approximation is constructed with analogous conditions on slopes and temporal differences and with the first two and last two strike coefficients fixed.}

\begin{proposition}
The cubic polyhedron has nonempty interior in the free coordinates for the open simple-knot meshes considered here, {with $n_T\geq4$ and $n_K\geq6$.}
\end{proposition}
\begin{proof}
{
Let $s=(s_j)_j$ be the cubic coefficient vector of $m$ in the strike basis. Polynomial reproduction implies that $s$ satisfies the fixed boundary coefficients. Moreover, $D_K^{(2)}s$ represents the affine function $2(L-x)/9$ in the degree-one reduced basis. The coefficient at the linear Greville point $y_j$ equals $2(L-y_j)/9$, by affine reproduction. All these coefficients are positive except the last one at $y_j=L$. The latter is identically zero for every vector satisfying the last three fixed strike coefficients.

Let $v_j=1$ for free strike indices and $v_j=0$ otherwise. For each temporal row $i$, set $a_{ij}^{(\varepsilon)}=s_j+\varepsilon r_i v_j$, with $r_i=i$ and $\varepsilon>0$. The perturbation leaves every fixed coefficient unchanged. If $t$ is the temporal knot vector, the calendar derivative coefficient in row $i$ and column $j$ is
\[
 \frac{3\varepsilon(r_{i+1}-r_i)v_j}{t_{i+4}-t_{i+1}}.
\]
The denominator is positive for the open simple-knot meshes. This coefficient is strictly positive at every free strike index and zero at each fixed index, where the calendar inequality is structural. In the strike direction write $d=D_K^{(2)}s$ and $e=D_K^{(2)}v$. The curvature coefficient in row $i$ is $d_j+\varepsilon r_i e_j$. The structural last entry is zero since $d_j=e_j=0$ there. For the other entries put $d_{\min}=\min_{y_j<L}d_j>0$ and $H=\max_{i,j}|r_i e_j|$. Choosing $0<\varepsilon<d_{\min}/(2(1+H))$ gives $d_j+\varepsilon r_i e_j\geq d_{\min}/2$ for every $y_j<L$.

After removing structural rows, all inequalities are strict at the resulting free vector $\xi_*$. In particular, if $G_{M,k}$ denotes a row of $G_M$, the radius
\[
 r=\frac12\min_{k:\,\|G_{M,k}\|_2>0}
 \frac{G_{M,k}\xi_*-h_{M,k}}{\|G_{M,k}\|_2}
\]
is positive (if there are no nonzero rows, the entire free space is feasible). By Cauchy--Schwarz, the Euclidean ball of radius $r$ centred at $\xi_*$ is contained in $\mathcal C_M$. This proves nonempty interior for each fixed mesh, without asserting that the radius is uniform under refinement.
}
\end{proof}
In particular a positive-definite Gaussian prior assigns positive probability to the constraints.

\begin{proposition}[Nodal representation floor]
If $F=1+c_x$ is continuous and nondecreasing, then on any cell $[a,b]$,
\[
 \inf_{q\in\R}\int_a^b|F(x)-q|\,dx=c(a)+c(b)-2c((a+b)/2).
\]
If $c$ is $C^4$, this equals $(b-a)^2c_{xx}((a+b)/2)/4+O((b-a)^4)$.
\end{proposition}
\begin{proof}
{
Write $\ell=b-a$ and $s=(a+b)/2$. If $U$ is uniform on $[a,b]$, the objective is $\ell\E|F(U)-q|$. Its subdifferential in $q$ is
\[
 \ell[2\Pp(F(U)<q)-1,\,2\Pp(F(U)\leq q)-1].
\]
Since $F$ is nondecreasing, $F(s)$ is a median of $F(U)$ and the subdifferential at $q=F(s)$ contains zero. This also covers intervals on which $F$ is constant. Hence
\begin{align*}
 \inf_q\int_a^b|F(x)-q|\,dx
 &=\int_a^s(F(s)-F(x))\,dx+\int_s^b(F(x)-F(s))\,dx\\
 &=\int_s^b F(x)\,dx-\int_a^s F(x)\,dx\\
 &=c(b)+c(a)-2c(s),
\end{align*}
where the last equality uses $F=1+c_x$ and equal half-cell lengths. With $r=\ell/2$, Taylor's formula gives
\[
 c(s\pm r)=c(s)\pm rc_x(s)+\tfrac12r^2c_{xx}(s)
 \pm\tfrac16r^3c_{xxx}(s)+O(r^4).
\]
The odd-order terms cancel on addition, leaving $r^2 c_{xx}(s)+O(r^4)$, as claimed. For a hat price representation the CDF is constant on each open cell, so the identity gives a lower bound on its cellwise $L^1$ error independently of the fitted coefficients.
}
\end{proof}
{Proposition 3 explains why the nodal distribution function can exhibit a substantial error even when prices are well approximated on a fixed mesh. In the numerical comparisons we assess distribution functions for both bases, whereas pointwise density errors are considered only for the cubic approximation. For probability measures with finite first moments, $W_1(\mu,\nu)=\int_{\R}|F_\mu(x)-F_\nu(x)|\,dx$ \citep{vallender1974}. The cellwise bound therefore contributes to a lower bound on $W_1$ when summed over the strike cells. Our central-domain CDF error integrates only over the evaluation region and is not the full Wasserstein distance.}

\section{Gaussian priors and inference}
\subsection{Exact collocation versus energy restriction}
{We construct the Gaussian prior to satisfy the four boundary equalities of Proposition 1 and the smoothness condition $c_{xx}(T,L)=0$ pathwise. The latter ensures continuity of the density at the right endpoint after extension by zero. At the left endpoint $c_x(T,0)=-1$ excludes an atom at zero. For Gaussian priors under linear boundary conditions, see \citet{lange2021} and \citet{dalton2024}, and, in a financial setting, \citet{cousin2016}.}

{In order that the reference mean be exactly representable in every cubic spline space, we seek a cubic polynomial satisfying the five boundary equalities. The three right-boundary conditions imply that $m$ is proportional to $(L-x)^3$. Imposing $m(0)=1$ gives $m(x)=(1-x/L)^3$, and the condition $m'(0)=-1$ then yields $L=3$. With $m''(x)=2(3-x)/9\geq0$ and $m_T=0$, Proposition 1 gives admissibility. Thus $L=3$ follows from the cubic mean construction, rather than from no-arbitrage.}

Let $Z$ be a centred unit-variance separable Gaussian field with Matérn-5/2 covariance in each coordinate. For a perturbation of the form $w(x)Z(T,x)$ to preserve the five boundary equalities for arbitrary sufficiently smooth latent trajectories, it is sufficient, and within this multiplicative construction necessary, to require
\[
 w(0)=w'(0)=0,\qquad w(L)=w'(L)=w''(L)=0.
\]
{Indeed, $(wZ)_x=w'Z+wZ_x$ and $(wZ)_{xx}=w''Z+2w'Z_x+wZ_{xx}$. We therefore choose the polynomial $x^2(L-x)^3$, which has the smallest nonzero degree compatible with the homogeneous conditions and does not vanish in the interior. For $u=x/L$, the derivative of $q(u)=u^2(1-u)^3$ is $u(1-u)^2(2-5u)$, so that its maximum is attained at $u=2/5$. Normalizing the envelope by its maximum, we define, for an amplitude $a>0$,}
\begin{equation}
 C_0(T,x)=m(x)+aw(x)Z(T,x),\qquad w(x)=\frac{(x/3)^2(1-x/3)^3}{0.4^2\,0.6^3}.
\end{equation}
{The field $C_0$ is the normalized call-price prior, and $a>0$ in (5) is a scalar amplitude distinct from the coefficient vector $\mathbf a$ in (3).}
{Since $w(1.2)=\max_{[0,3]}w=1$, the amplitude $a$ is the maximum pointwise prior standard deviation. This normalization is used in the main experiments. The covariance before truncation is}
\[
 \Cov(C_0(T,x),C_0(T',x'))=a^2w(x)w(x')k_T(T,T')k_x(x,x'),
\]
{Here $k_T,k_x$ are the unit-variance Matérn correlations. The boundary decay of $w$ yields the normalized margins used in Appendix A. In the interior, $C_{0,T}/w=aZ_T$, and $C_{0,xx}/(L-x)$ extends continuously to $L$. The derivative inequalities still require conditioning. Appendix B.2 considers an alternative envelope.} Write $c_M=b_M+\Phi_M^\top\xi$. {Here $b_M(T,x)$ is the deterministic contribution of the fixed coefficients and $\Phi_M(T,x)\in\R^M$ collects the basis functions associated with the free coefficients.} At free Greville collocation sites, let $B$ be the square design matrix and $K$ the target covariance of the centred price values (including the envelope). The exact Gaussian collocation prior is the pushforward
\begin{equation}
 \mu_M=B^{-1}(m_X-b_X),\qquad \Gamma_M=B^{-1}KB^{-\top}.
\end{equation}
It is implemented without a nugget. {The cubic matrix is invertible also for the open nonuniform simple-knot meshes used numerically. Indeed, the design factors into the full maturity collocation matrix and the strike submatrix with rows and columns indexed by the same free indices. The ordered interior Greville sites lie strictly inside the supports of their corresponding B-splines. The Schoenberg--Whitney theorem, applied to the selected B-splines and sites \citep[Chapter XIII]{deboor2001}, therefore gives nonsingularity of the strike submatrix. In maturity the two endpoint rows select the first and last coefficients under the open-knot convention, and eliminating these rows and columns leaves an interior submatrix to which the same theorem applies. The Kronecker product is consequently invertible. This argument establishes finite-mesh invertibility, not the uniform inverse bounds needed for Theorem 1.} In the hat model the corresponding free nodal sites are used. In contrast, on an oversampled anchor grid $A$ with full-column-rank design $B$, the energy construction has precision
\begin{equation}
 P_M=B^\top S^{-1}B,\qquad S=K_A+a^2\eta I,
\end{equation}
where $\eta=10^{-4}$ in the numerical benchmarks unless stated otherwise. The mean is the exact representation of $m$ for cubic splines. The hat collocation mean interpolates $m$ at the free nodes with the prescribed boundary coefficients; the hat energy benchmark uses a discrete least-squares mean projection with those boundary coefficients fixed. Thus the two bases and the two hat priors need not have identical mean functions. 

\begin{proposition}[Implicit conditioning]
Let $Y=U+\epsilon$ where $U$ is the centred target field on the anchor grid and $\epsilon\sim\N(0,a^2\eta I)$ is independent. Set $G=(B^\top S^{-1}B)^{-1}B^\top S^{-1}$. If $R$ has full row rank and $\ker R=\Imop B$, then
\[
 GY\sim\N(0,P_M^{-1}),\qquad BGY\overset{\mathcal L}=Y\mid RY=0.
\]
\end{proposition}
\begin{proof}
{
The positive-definite covariance of $Y$ is $S$, and $P_M=B^\top S^{-1}B$ is positive definite by the full column rank of $B$. With $G=P_M^{-1}B^\top S^{-1}$, we have $GB=I$ and
\[
 GSG^\top=P_M^{-1}B^\top S^{-1}B P_M^{-1}=P_M^{-1}.
\]
Let $J=BG$ and $V=(I-J)Y$. The identities $J^2=J$ and $\operatorname{Im}J=\operatorname{Im}B$ follow from $GB=I$. Further,
\[
 \Cov(GY,V)=GS(I-J)^\top
 =P_M^{-1}B^\top(I-G^\top B^\top)=0.
\]
The joint vector is Gaussian, so $GY$ and $V$ are independent. As $RB=0$, one has $RY=RV$. The restriction of $R$ to $\operatorname{Im}(I-J)$ is injective, because its kernel is $\operatorname{Im}B=\operatorname{Im}J$ and complementary projection ranges intersect only at zero. This restriction is onto the codomain of $R$, since both have dimension $\dim(Y)-M$. It follows that $V$ is a deterministic linear function of $RY$. Under the Gaussian conditional law at $RY=0$, $V$ vanishes, while $GY$ retains its unconditional Gaussian distribution by independence. Substituting into $Y=BGY+V$ yields the asserted identity in law. The conditioning at zero is understood via the continuous Gaussian conditional kernel; it is well defined since $RSR^\top$ is positive definite (the vacuous zero-row case gives $J=I$).
}
\end{proof}
For cubic splines the identity yields a direct coupling and explains a possible limiting distortion. On the last strike cell the centred spline is $q(T)(3-x)^3$. Put $w(x)=\kappa x^2(3-x)^3$, where $\kappa=[3^5(0.4^2\,0.6^3)]^{-1}$, and include two anchor points $x_1=3-\delta$, $x_2=3-2\delta$ in that cell at a fixed maturity. The contrast
\[
 H_\delta=\delta^{-1}\left[\frac{x_1^2Y(x_1)}{aw(x_1)}-\frac{x_2^2Y(x_2)}{aw(x_2)}\right]
\]
vanishes on the spline range. {Indeed, on the spline range $x^2Y(x)/(aw(x))$ is constant on the last cell, since $w(x)=\kappa x^2(3-x)^3$. The signal component of $H_\delta$ is the backward difference of $x^2Z(x)$ across $[3-2\delta,3-\delta]$. Mean-square differentiability gives the limit $H=6Z(3)+9Z_x(3)$ in $L^2$. The independent anchor noises contribute variance
\[
 \frac{\eta}{\kappa^2\delta^2}
 \left(\frac1{\delta^6}+\frac1{(2\delta)^6}\right)
 =\frac{65\eta}{64\kappa^2\delta^8}.
\]
If $x_*$ is an interior anchor distinct from these two points, its normalized noise is independent of the contrast noise. Its variance is $\eta/w(x_*)^2$ and tends to zero when $\eta=o(\delta^8)$. Conditioning on all contrasts $RY=0$ can only reduce the Gaussian conditional variance relative to conditioning on $H_\delta=0$ alone, since $H_\delta$ is a linear contrast annihilating $B$ and hence factors through $R$.} If $\eta=o(\delta^8)$, Proposition 4 and Gaussian conditional variance imply at any fixed interior anchor $x_*$
\begin{equation}
 \limsup\Var\left(\frac{C_M(x_*)-m(x_*)}{aw(x_*)}\right)\leq1-\frac{\Cov(Z(x_*),H)^2}{\Var H}.
\end{equation}
{Indeed, for $U_\delta=Y(x_*)/[aw(x_*)]$, the scalar Gaussian conditional variance formula gives
\[
 \Var(U_\delta\mid H_\delta=0)=\Var(U_\delta)-
 \frac{\Cov(U_\delta,H_\delta)^2}{\Var(H_\delta)}.
\]
Here $U_\delta\to Z(x_*)$ and $H_\delta\to H$ in $L^2$, and $\Var(H)>0$ because $\Cov(Z(3),Z_x(3))=0$ by stationarity and evenness of the differentiable covariance. Thus (8) follows on taking the limit of this scalar conditional variance. Moreover, $\Cov(Z(x_*),H)$ converges to $\Cov(Z(3),H)=6$ as $x_*\uparrow3$. The right-hand side of (8) is therefore strictly below one for fixed interior anchors sufficiently close to 3. Since the untruncated laws in question are centred Gaussian after subtraction of $m$, this variance gap prevents convergence of their one-point marginal laws to the target unit-variance Gaussian.} General convergence of the energy prior to (5) is therefore false. This counterexample concerns particular anchor sequences and the untruncated prior, not every finite market grid.

\begin{figure}[!ht]\centering
\includegraphics[width=.72\linewidth]{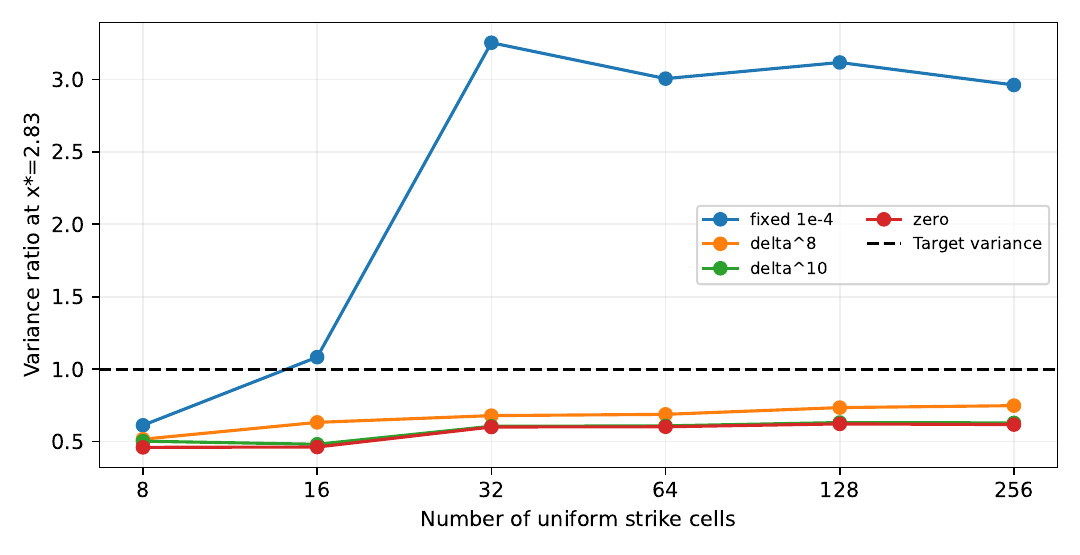}
\caption{Variance ratio at a fixed interior anchor under different nugget policies. The horizontal dashed line is the target GP variance.}\label{fig:energy_variance}
\end{figure}

{Figure~\ref{fig:energy_variance} illustrates the variance gap for a single maturity slice. With 256 strike cells, the normalized variance is 0.6295 for $\eta=\delta^{10}$ and 0.6178 for zero nugget, against the target variance of one. The one-contrast asymptotic upper bound is 0.7566 in this example, not a bound at every finite mesh. Appendix D.2 gives the anchor grid and the covariance calculation. The fixed nugget used in the numerical benchmarks belongs to a different regime.}
\FloatBarrier
\subsection{Posterior and numerical estimation}
For observations $y=b_o+H_o\xi+\varepsilon$ with covariance $\Sigma_o>0$, set $P=\Gamma_M^{-1}$ and
\[
 H=P+H_o^\top\Sigma_o^{-1}H_o,\qquad \bar\xi=H^{-1}(P\mu_M+H_o^\top\Sigma_o^{-1}(y-b_o)).
\]
The posterior is $\N(\bar\xi,H^{-1})$ restricted to $\mathcal C_M$. {Hyperparameters are obtained by maximizing an auxiliary likelihood on training prices and then held fixed. In the numerical implementation, this is the untruncated continuous-field likelihood $\ell_{\rm GP}(\vartheta)=\log\varphi_N(y;m_o,K_o+\Sigma_o)$, where $m_o$ and $K_o$ are the mean vector and covariance matrix of (5) at the observation sites, and $\varphi_N$ denotes the $N$-variate Gaussian density. By contrast, the untruncated finite-dimensional model has marginal log likelihood
\[
 \ell_M(\vartheta)=\log\varphi_N(y;b_o+H_o\mu_M,H_o\Gamma_M H_o^\top+\Sigma_o).
\]
For $A_M=\{\xi\in\mathcal C_M\}$, Bayes' rule within this same finite-dimensional model gives
\[
 \ell_{M,A_M}(\vartheta)=\ell_M(\vartheta)+\log\Pp_{M,\vartheta}(A_M\mid y)-\log\Pp_{M,\vartheta}(A_M).
\]
The two probabilities are computed under the untruncated finite-dimensional law. In general $\ell_{\rm GP}\ne\ell_M$ because the observation-site covariances (and possibly the means) differ. Our auxiliary optimization therefore neither maximizes the exact constrained likelihood nor necessarily the untruncated finite-dimensional marginal likelihood.}
{For the collocation coefficients in (6), write $\Gamma_M=a^2\Gamma_{M,\ell}$, with $\ell=(\ell_T,\ell_x)$ fixed. Under independent observation errors of assumed standard deviation $s_o$, the MAP minimizes
\[
 \|y-b_o-H_o\xi\|^2+(s_o/a)^2(\xi-\mu_M)^\top\Gamma_{M,\ell}^{-1}(\xi-\mu_M),\qquad \xi\in\mathcal C_M.
\]
Equivalently, with $\zeta=\xi-\mu_M$, the residual is $y-b_o-H_o\mu_M-H_o\zeta$, the quadratic penalty is centred at zero and the feasible set is $\{\zeta:G_M\zeta\geq h_M-G_M\mu_M\}$. The implementation uses these centred coordinates for the cubic reference mean.
The minimizer is unchanged when $(a,s_o)$ is replaced by $(ka,ks_o)$ for $k>0$. The untruncated posterior mean is also unchanged, but its covariance is multiplied by $k^2$. Financial conditioning generally changes the posterior mean and interval widths in a different manner, since the admissible set is kept fixed. Hence the invariance of the MAP does not imply invariance of the conditional law. Appendix D.3 examines this distinction numerically.} In the market experiments we model the bid and ask as the order statistics of two observations $Y_1,Y_2$ of a common latent price, with independent $\N(0,\sigma^2)$ errors. Conditional on the latent price, the midpoint $U=(Y_1+Y_2)/2$ and signed half-difference $V=(Y_2-Y_1)/2$ are jointly Gaussian and have zero covariance. Thus $U$ and $V$ are independent, with variance $\sigma^2/2$ each, and ordering replaces $V$ by $|V|$ without destroying independence. The absolute half-spread consequently has a half-normal law. This justifies the auxiliary likelihood under the assumed model, not as an empirically validated microstructure specification.

With $H=R^\top R$, set $z=R(\xi-\bar\xi)$. The maximum a posteriori (MAP) estimate solves $\min_{Az\geq b}\|z\|^2/2$, where $A=G_MR^{-1}$, $b=h_M-G_M\bar\xi$. In practice QR of the stacked prior and observation precision factors avoids forming normal equations. We check the Karush--Kuhn--Tucker (KKT) conditions using primal feasibility, stationarity and relative duality gap, with respective original-coordinate and relative tolerances $10^{-8},10^{-5},10^{-5}$ (whitened primal tolerance $10^{-7}$). {For posterior sampling we use directional Gibbs with deterministic log-barrier preconditioning (Section 7.1).} Following \citet{vehtari2021}, four chains are assessed with rank-normalized $\widehat R<1.01$ and bulk and tail effective sample sizes above 400 on coefficients, whitened coordinates and selected financial functionals. {Statistical calibration is assessed separately in Section 7 and Appendix D.} See \citet{pakman2014} for an alternative exact-reflection Hamiltonian sampler for truncated Gaussians.

\section{Convergence of constrained collocation}
{We now investigate the convergence of the constrained collocation approximation as the two mesh widths tend to zero. We consider open uniform tensor meshes and use the boundary-weighted interpolation estimates established in Appendix A. This approach exploits the regularity of the Matérn-5/2 field up to second order, without requiring third-order pathwise derivatives. The theorem is restricted to uniform meshes.}
\begin{theorem}
Let $C_0$ be (5) with fixed positive amplitude and length scales, on a compact rectangle with $T_0<T_1$. Couple the cubic collocation $C_h$ to $C_0$ through its values at the free Greville sites, fixing the endpoint jets. Let $A=\{C_{0,T}\geq0,C_{0,xx}\geq0\}$ and $A_h$ denote the coefficient constraints (4). For open uniform meshes with sufficiently many cells and without a nugget,
\[
 \Pp(A)>0,\qquad \mathbf1_{A_h}\longrightarrow\mathbf1_A\quad\text{a.s.}
\]
{As both uniform mesh widths $h_T$ and $h_K$ tend to zero along a deterministic refining sequence, the constrained prior laws and posterior laws for a fixed finite set of observations with positive fixed Gaussian noise variance converge weakly on
\[
 \mathcal X=\{c\in C(\mathcal D):c_T,c_x,c_{xx}\in C(\mathcal D)\},\qquad
 \|c\|_{\mathcal X}=\|c\|_\infty+\|c_T\|_\infty+\|c_x\|_\infty+\|c_{xx}\|_\infty.
\]
Derivatives at the endpoints are understood one-sided.}
\end{theorem}
The theorem concerns approximation of a fixed target law; it does not establish statistical consistency towards a data-generating density. For an energy prior coupled to collocation, a sufficient transfer criterion is $\log(2M)\max_i(W_MV_MW_M^\top)_{ii}\to0$, where $V_M$ is the covariance of the coefficient difference and $W_M$ contains calendar and second-derivative coefficient maps divided by their positive boundary weights (Appendix A). The Gaussian union bound controls the maximum normalized coefficient discrepancy. This criterion is not established for the nonuniform energy grids used numerically; for the cubic construction the two coefficient means coincide, so the coupled difference is centred.

\section{Synthetic experiments}
{We first assess the approximation on data for which the risk-neutral distribution is known. To examine the effect of a nonconstant implied volatility smile, we consider, in addition to Black--Scholes (BS), the arbitrage-free SSVI parameterization of \citet{gatheral2014}. Their analytic prices and derivatives serve as reference quantities in the initial comparison of spline representations. Appendix~\ref{app:ssvi_benchmark} extends this experiment to a calibrated SSVI benchmark and a lognormal mixture.

We generate 600 normalized call observations on a uniform $12\times50$ tensor grid covering $[0.28,1.68]\times[0.42,1.82]$, including the endpoints, with independent Gaussian noise of standard deviation $3\times10^{-4}$. The BS volatility is 0.245. For SSVI we take $\theta(T)=0.245^2T$, $\rho=-0.45$ and $\varphi(\theta)=2.4/(1+\theta)$. For each of eight independent noise realizations per generator, we estimate common Matérn-5/2 hyperparameters by the auxiliary likelihood and fit the four basis--prior combinations at $M=60,120,240$, with six temporal coefficients and uniform open meshes. Energy anchors are the union of distinct knots, cell midpoints and Greville sites in each coordinate; the free designs have full column rank. The seeds are 2026120300 through 2026120307 for BS, increased by 100 for SSVI. The analytic prices, distribution functions and densities are used for evaluation on a $31\times281$ grid in $[0.28,1.68]\times[0.42,1.82]$. The error criteria are the root mean square error (RMSE) of prices, the mean integrated absolute error of the cumulative distribution function (CDF), and, for cubic splines, the risk-neutral density (RND) RMSE. All 192 MAP fits satisfy the numerical KKT criteria. One BS auxiliary likelihood optimization (replicate index 6) does not report success; its twelve fits are excluded from all matched comparisons, leaving seven BS and eight SSVI noise realizations (180 fits).}

{To assess the magnitude of the support restriction in these experiments, consider the largest evaluation maturity, $T=1.68$. The probability beyond $L=3$, given by $-c_x(T,3)$, is $1.48\times10^{-4}$ under BS and $1.26\times10^{-4}$ under SSVI (including the strike derivative of the implied total variance). The corresponding call prices are $3.73\times10^{-5}$ and $4.66\times10^{-5}$, both smaller than the standard deviation of the observation noise. The effect of imposing the boundary value on the estimated interior density cannot, however, be inferred from these quantities alone. Appendix B.2 examines the sensitivity to alternative support bounds.}

\begin{figure}[!ht]\centering\includegraphics[width=.98\linewidth]{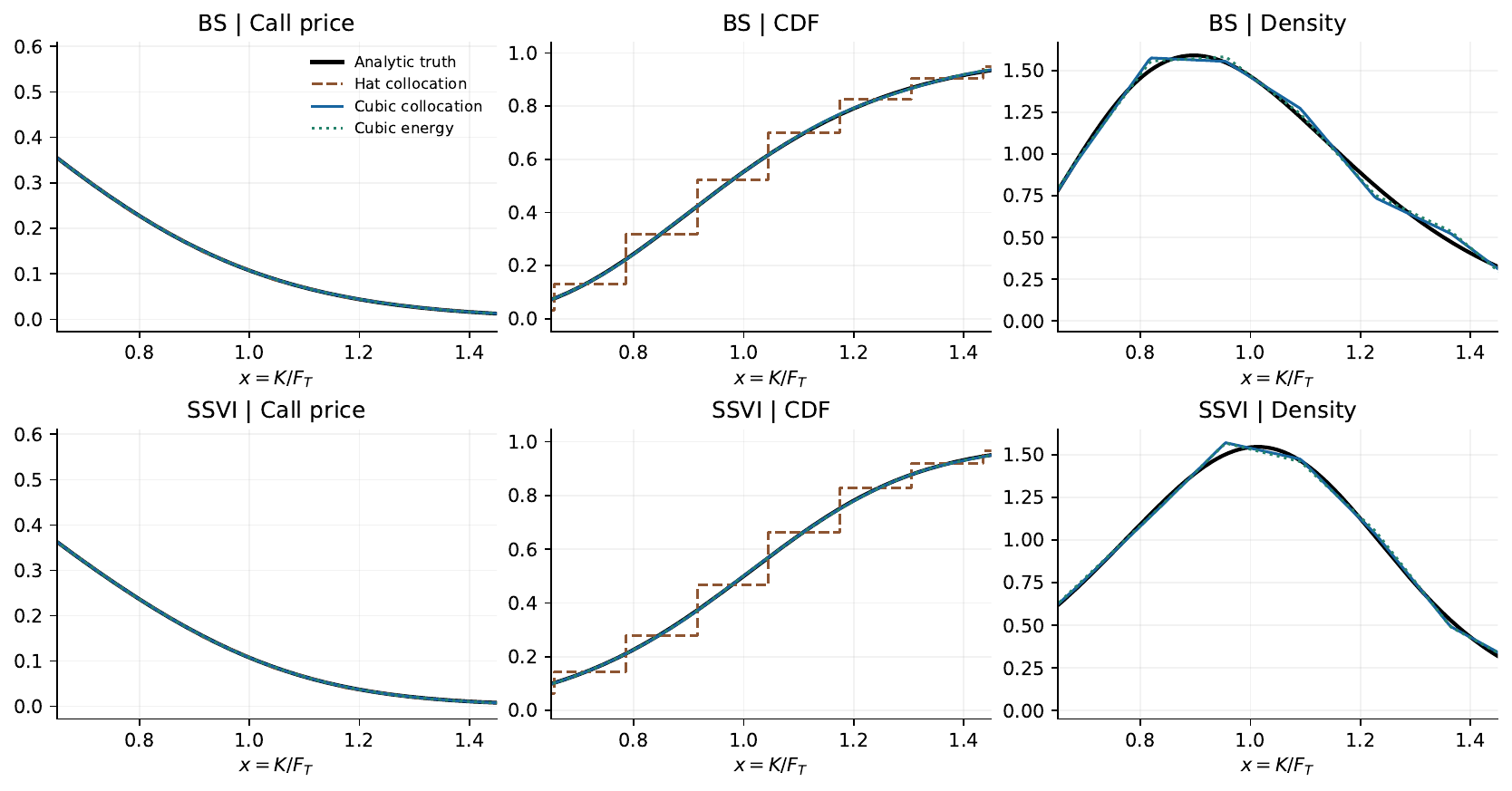}\caption{Normalized call, CDF and density at $T=1.2133$ for the first noise realization and rank 120. Hat second derivatives are not plotted as ordinary densities.}\label{fig:final_synthetic}\end{figure}

\begin{table}[!ht]\centering\small
\caption{Mean synthetic errors for the four basis--prior combinations at each free dimension. Seven BS and eight SSVI realizations are retained. Price RMSE is multiplied by $10^4$ and integrated CDF error by $10^3$. Hat second derivatives are atomic, so density RMSE is not reported.}\label{tab:factorial}
\begin{tabular}{rlrrrrrr}\toprule
& &\multicolumn{3}{c}{BS}&\multicolumn{3}{c}{SSVI}\\\cmidrule(lr){3-5}\cmidrule(lr){6-8}
$M$&Basis / prior&Price&CDF&RND&Price&CDF&RND\\\midrule
60 & Hat / collocation & 21.162 & 57.757 & -- & 20.985 & 57.379 & --\\
 & Hat / energy & 21.161 & 57.756 & -- & 20.978 & 57.399 & --\\
 & Cubic / collocation & 8.429 & 7.285 & 0.11810 & 2.746 & 3.507 & 0.06088\\
 & Cubic / energy & 8.425 & 7.282 & 0.11798 & 2.736 & 3.493 & 0.06077\\
120 & Hat / collocation & 6.452 & 32.475 & -- & 6.337 & 32.154 & --\\
 & Hat / energy & 6.442 & 32.515 & -- & 6.339 & 32.202 & --\\
 & Cubic / collocation & 1.103 & 1.414 & 0.03584 & 0.921 & 1.228 & 0.02980\\
 & Cubic / energy & 0.845 & 1.244 & 0.03220 & 0.827 & 1.251 & 0.03026\\
240 & Hat / collocation & 2.227 & 17.651 & -- & 2.226 & 17.508 & --\\
 & Hat / energy & 2.294 & 17.939 & -- & 2.318 & 17.905 & --\\
 & Cubic / collocation & 0.982 & 1.629 & 0.04398 & 0.968 & 1.682 & 0.04662\\
 & Cubic / energy & 1.014 & 2.282 & 0.07543 & 1.017 & 2.418 & 0.07850\\
\bottomrule\end{tabular}\end{table}
{Table~\ref{tab:factorial} shows that at rank 120 cubic collocation reduces the integrated CDF error relative to hat collocation by 95.6\% under BS and 96.2\% under SSVI, consistently with the representation effect in Proposition 3. The two cubic priors have comparable mean density errors at this rank. Increasing the rank to 240 reduces the price error in several configurations but increases the mean density RMSE for both cubic priors and both generators. This separates the approximation of the prescribed Gaussian law from the statistical inverse problem of estimating its derivatives from noisy prices.}
{Figure~\ref{fig:final_synthetic} compares individual estimates under both generators. The hat CDF is piecewise constant whereas the cubic fits have continuous densities. The price curves alone conceal some of the differences in the derivatives.}
\FloatBarrier

{A calibrated parametric benchmark complements the comparison of bases. We fit the three-parameter SSVI specification of Appendix E to the same noisy prices and introduce a lognormal-mixture generator with call price $0.65c_{\rm BS}(T,x;0.12)+0.35c_{\rm BS}(T,x;0.36)$. Table~\ref{tab:ssvi_bench_rnd} reports mean density errors over ten paired realizations for each generator and noise level. Correctly specified SSVI is markedly more accurate for BS and SSVI data. Under the mixture, both cubic estimators improve on the restricted SSVI family, while the penalized spline is slightly more accurate than the GP at rank 240. The gain under misspecification is thus not specific to the Gaussian prior. Appendix E gives the calibration constraints, price and CDF results and density slices.}
\begin{table}[!ht]\centering\small
\caption{Mean RND RMSE over ten matched realizations.}\label{tab:ssvi_bench_rnd}
\begin{tabular}{llrrrrr}\toprule
Generator & $10^4\sigma_o$ & SSVI & GP 120 & Spline 120 & GP 240 & Spline 240\\\midrule
BS & 1 & \textbf{0.000152} & 0.02902 & 0.02779 & 0.02379 & 0.01050\\
BS & 3 & \textbf{0.000456} & 0.03534 & 0.03099 & 0.05263 & 0.02114\\
SSVI & 1 & \textbf{0.000172} & 0.02493 & 0.02462 & 0.02053 & 0.01241\\
SSVI & 3 & \textbf{0.000515} & 0.02917 & 0.02885 & 0.04465 & 0.02813\\
Mixture & 1 & 0.17987 & 0.11336 & 0.11311 & 0.03878 & \textbf{0.03229}\\
Mixture & 3 & 0.17988 & 0.11461 & 0.11419 & 0.06267 & \textbf{0.05742}\\
\bottomrule\end{tabular}
\end{table}
\FloatBarrier
\section{Empirical validation}
\subsection{SPX data and holdout design}
{We use the 2019 SPX put quotes of \citet{chataigner2021}, obtained from the associated \href{https://github.com/mChataign/Beyond-Surrogate-Modeling-Learning-the-Local-Volatility-Via-Shape-Constraints/tree/63304824c5775927b7495383ec2c9cd0277e5845/code/GP}{public repository}. The data contain 1,720 distinct training puts and 1,755 distinct test puts at 26 maturities, with no overlap by strike, maturity and option type. For a controlled study of strike and maturity interpolation, we select maturities with zero-based ordered indices $0,4,8,12,16,19,22,25$ and retain 16 strikes from each maturity in each file. If $n$ quotes are available at a maturity, the zero-based ordered strike indices are $\lfloor j(n-1)/15\rfloor$, $j=0,\ldots,15$. This deterministic subsample contains 128 training and 128 disjoint test prices. No price or error criterion is used to select the subsample. The selection preserves the supplied train--test partition. The empirical analysis is restricted to this subsample, representing 7.4\% of the available training contracts.}

{Using the supplied carry factors and the spot $S_0=2859.53$ specified in the original MATLAB import script, we normalize the observed puts by $x=\text{ChangedStrike}/S_0$ and $p=P/(S_0D_q)$ and transform them into calls by $c=p+1-x$. The normalized noise scale is the root mean square of the training half-spreads (with floor $10^{-6}$). The common auxiliary likelihood is fitted to training midquotes. The six maturity basis functions have geometrically spaced distinct knots. The strike mesh uses uniform cells on the range of training strikes and three cells on either side up to 0 and 3. This rule, fixed for this experiment, is applied separately for each basis at matched free dimensions 60 and 120. Energy anchors and nugget are as in Section 5. All test prices are converted back to SPX points.}

{For maturity holdouts, we remove four blocks of the six interior maturities, indexed modulo four. The two extreme maturities remain in training. Each fold predicts the original test quotes at its omitted maturities, and the four test blocks comprise 96 contracts in total. Carry factors are those provided in the source; the auxiliary hyperparameters, mesh and noise scale are recomputed on the reduced training set. All comparisons use the same holdouts. These overlapping training folds share a single market date and are not independent market regimes.}

\subsection{Matched-space roughness control}
The comparison to hats does not by itself identify a gain from a prescribed Gaussian covariance. We therefore use the same cubic space and financial polyhedron as in the GP fits, with the deterministic criterion
\[
 N^{-1}\sum_{i=1}^N(y_i-c_M(T_i,x_i))^2+\lambda\int_{[0,1]^2}\big[(\partial_v^3\widetilde c_M)^2+(\partial_u^2\widetilde c_M)^2\big]\,du\,dv,
\]
{where $u,v$ are affine maturity and strike coordinates on the unit square. The penalty is evaluated by four-point Gauss quadrature on each cell. The estimator serves as a matched-space control inspired by the spline literature, rather than a replication of \citet{fengler2015}. For the market strike holdouts, we select $\lambda\in\{10^{-14},\ldots,10^{-6}\}$ by minimizing the validation price RMSE in normalized coordinates, using every fifth ordered training strike within each maturity, and refit on the full training set. The outer training mesh and noise scale remain fixed in this inner split. The spline comparison is restricted to strike holdouts. Appendix E uses a separate, extended penalty search on the synthetic data.}

\begin{table}[!ht]\centering\small
\caption{Independent SPX subsample experiment. Strike holdout: 128 test puts. Calendar holdout: pooled RMSE on 96 test puts across four omitted-maturity blocks. Errors are in index points; inside denotes the percentage of test prices within the quoted bid--ask spread.}\label{tab:spx_subset}
\begin{tabular}{rlrrr}\toprule
$M$&Estimator&Strike RMSE&Inside (\%)&Calendar RMSE\\\midrule
60 & Hat / collocation & 15.213 & 22.7 & 15.332\\
 & Hat / energy & 15.217 & 20.3 & 15.139\\
 & Cubic / collocation & 29.891 & 18.0 & 28.324\\
 & Cubic / energy & 29.890 & 18.0 & 28.324\\
 & Roughness spline & 29.891 & 18.8 & --\\
120 & Hat / collocation & 2.557 & 51.6 & 2.941\\
 & Hat / energy & 2.302 & 57.8 & 2.620\\
 & Cubic / collocation & 1.515 & 53.9 & 1.743\\
 & Cubic / energy & 1.219 & 70.3 & 1.475\\
 & Roughness spline & 1.220 & 70.3 & --\\
\bottomrule\end{tabular}\end{table}
{All 42 final fits meet the numerical KKT thresholds, and all five auxiliary likelihood optimizations report success. Seventeen of eighteen spline validation candidates pass the KKT checks; the selected penalties are $10^{-11}$ and $10^{-12}$ at ranks 60 and 120, respectively. The maximal original-coordinate constraint violation is $1.60\times10^{-10}$ and the maximal normalized stationarity residual is $2.12\times10^{-12}$. Table~\ref{tab:spx_subset} shows a clear rank effect. At rank 60 both cubic priors have larger price errors than the corresponding hat priors. At rank 120, the cubic estimates improve on the matched hat estimates in both holdout designs. The energy MAP and roughness spline have nearly equal strike-holdout errors. To diagnose the large error at rank 60, we also minimize the training mean absolute price error in SPX points over the same affine spline spaces, with and without the coefficient inequalities, without any prior or roughness penalty. Writing $r_i$ for the absolute price residual bound, this is a linear program with objective $N^{-1}\sum_i r_i$, $r_i\geq \pm(P_i-\widehat P_i(\xi))$, and, in the constrained case, $\xi\in\mathcal C_M$. At rank 60 the minimum for the cubic space rises from 0.595 to 19.028 when the inequalities are imposed, against 4.958 and 7.987 for hats. At rank 120 the corresponding cubic minima are 0.173 and 0.486, against 0.775 and 0.807 for hats. All eight linear programs pass primal, dual and duality-gap checks at tolerance $10^{-7}$. The constrained cubic minimum at rank 60 already exceeds the hat collocation training RMSE (14.662); the mean absolute error is a lower bound on RMSE. Thus the admissible space on this coarse mesh is restrictive even without Gaussian regularization. The diagnostic does not isolate the individual roles of the mesh, fixed boundary coefficients and sufficient coefficient inequalities, and is not a causal analysis of test errors. Neither the cubic basis nor the Gaussian prior guarantees superior prediction at every fixed dimension. The market density is unobserved, so the price holdouts cannot assess its reconstruction error.}

\subsection{Exploratory external captures}
{Appendix C examines strike interpolation on two additional multi-expiry SPXW quote samples from 2026. The source conventions and synchronization are less secure than in the primary SPX archive, and one capture has substantial put--call parity discrepancies. We treat these results as exploratory evidence, not an independent confirmation of market-density accuracy or a test across market regimes.}

\section{Posterior uncertainty and its limits}
\subsection{Geometry-aware directional Gibbs sampling}
The admissible polyhedron can be highly anisotropic even after whitening. {Directional Gibbs updates for truncated Gaussian laws are studied by \citet{christen2017}. Here we construct a fixed set of directions from the local geometry of the constraint polyhedron.} For a strictly feasible $z_0$, use the log-barrier objective
\[
 \Psi_\tau(z)=\tfrac12\|z\|^2-\tau\sum_i\log(a_i^\top z-b_i),\qquad H_\tau(z)=I+\tau A^\top\diag((Az-b)^{-2})A.
\]
We approximately minimize this objective at successive $\tau=1,.3,.1$. At the final interior point, factor $H_{.1}=U^\top U$. Normalize the columns of $U^{-1}$ and $U^{-1}Q$ for a fixed orthogonal $Q$ to construct $2M$ directions. For each unit direction $v$, the admissible displacement interval is
\[
 \ell=\max_{a_i^\top v>0}\frac{b_i-a_i^\top z}{a_i^\top v},\qquad r=\min_{a_i^\top v<0}\frac{b_i-a_i^\top z}{a_i^\top v}.
\]
Empty maxima/minima are interpreted as $-\infty/+\infty$. The exact one-dimensional conditional is $\N(-v^\top z,1)$ restricted to $[\ell,r]$. It preserves the target by conditioning on the orthogonal projection onto $v^\perp$. Composing such kernels in a random permutation independent of the current state preserves invariance. Directions span the space and remain fixed throughout each retained campaign. Initial chains are placed strictly inside the polyhedron between the feasible MAP and barrier point; continued runs may start from the endpoints of the initial chains. This is geometry-informed preconditioning of a fixed-direction sampler, not ongoing adaptive MCMC.

\subsection{Posterior distributions on the SPX subsample}
{We apply the directional sampler to the rank-120 cubic collocation fit of Section 6, using the same training data, fitted hyperparameters and noise scale. Four chains with 500 initial sweeps and 4,000 retained states per chain are run with distinct seeds. The maximum rank-normalized $\widehat R$ is 1.00471, with minimum bulk ESS above 1,129 and minimum tail ESS above 1,671 on the whitened and free coordinates and 45 selected price, CDF and density evaluations. The maximum coefficient-constraint violation across retained draws is below $10^{-15}$. The MAP and posterior mean have test price RMSEs of 1.515 and 1.800 index points, with 53.9\% and 31.3\% bid--ask inclusion, respectively. Posterior averaging is therefore not necessarily beneficial for this price prediction task.}

\begin{figure}[!ht]\centering\includegraphics[width=.98\linewidth]{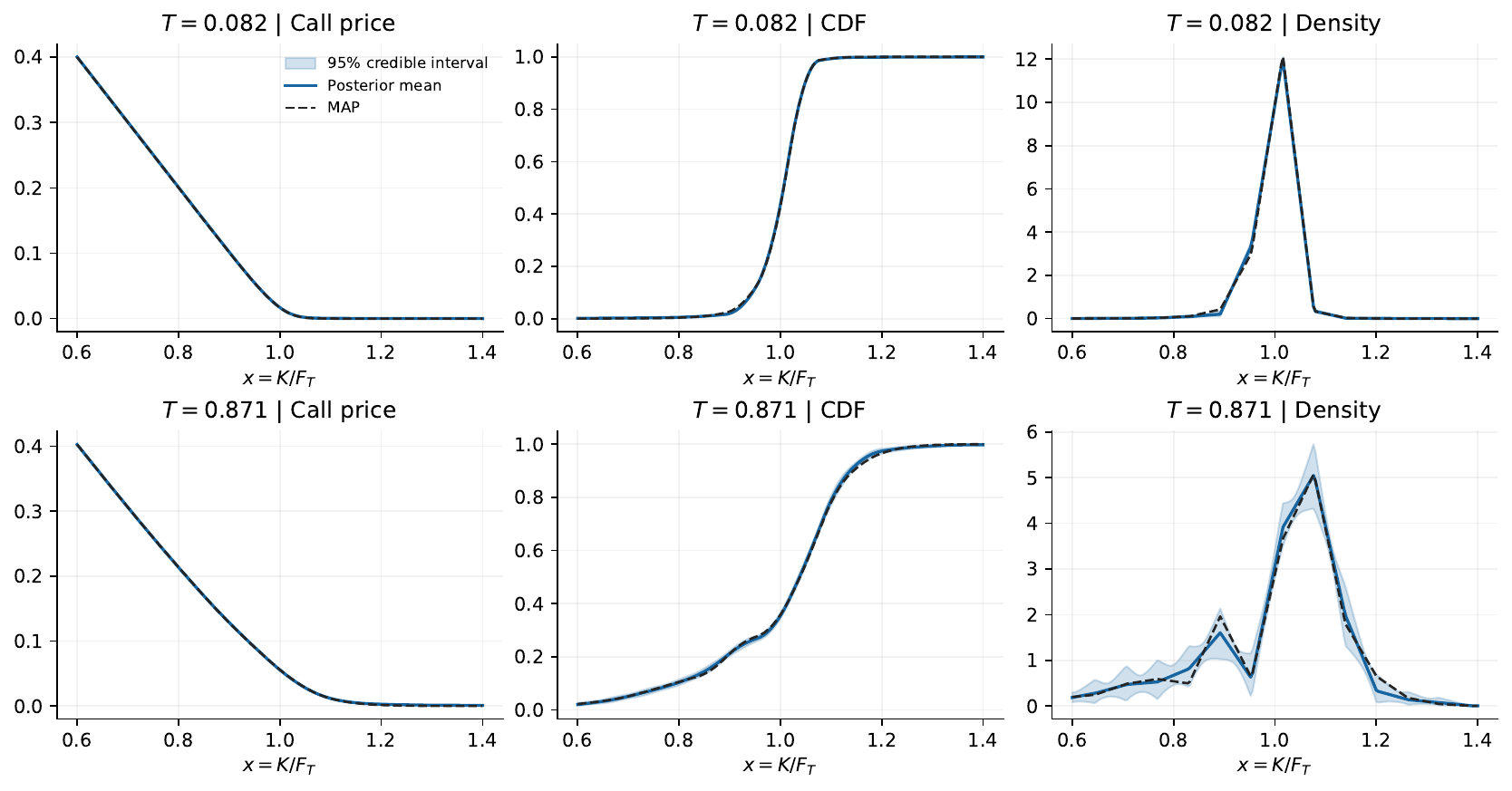}\caption{SPX subsample, $M=120$, cubic collocation. MAP, posterior mean and marginal 95\% credible intervals at two observed maturities. The interval widths reflect the conditional model with fixed estimated hyperparameters, not observed density errors or simultaneous confidence bands.}\label{fig:spx_bands}\end{figure}
{The price and derivative uncertainty may behave differently, as illustrated in Figure~\ref{fig:spx_bands}. The reconstructed density and distribution also give direct conditional estimates of financial functionals. For example, the normalized digital call price and an interval probability are}
\[
 \mathbb Q(X_T>x)=-c_x(T,x),\qquad
 \mathbb Q(a<X_T\leq b)=c_x(T,b)-c_x(T,a).
\]
{For each sampled CDF, we compute the risk-neutral quantile $q_p(T)=\inf\{x:F(T,x)\geq p\}$ by linear interpolation in the inverse CDF on the grid $x_j=j/1000$, $j=0,\ldots,3000$. We apply a cumulative maximum to the sampled grid values to guard against numerical decreases. For the first crossing $j=\min\{k:F_k\geq p\}$, when $F_{j-1}<p\leq F_j$, the interpolated value is $x_{j-1}+(x_j-x_{j-1})(p-F_{j-1})/(F_j-F_{j-1})$. Among the 16,000 posterior draws at the reported maturity, there are no exact grid-level ties for $p\in\{0.05,0.5,0.95\}$, and this first-crossing formula agrees with the implemented interpolation to within $2.3\times10^{-16}$. Table~\ref{tab:spx_func} reports marginal summaries at $T=0.419$. The quantile inversion is a numerical approximation, and the quoted intervals are conditional on the fitted prior and noise scale. The five reported scalar functionals also pass the stated MCMC diagnostic thresholds.}
\begin{table}[!ht]\centering\small
\caption{SPX subsample: posterior medians and central 95\% credible intervals at $T=0.419$. Quantiles are in forward-normalized units.}\label{tab:spx_func}
\begin{tabular}{lrrr}\toprule
Functional&Median&2.5\%&97.5\%\\\midrule
$\mathbb Q(X_T>1)$&0.6357&0.6266&0.6427\\
$\mathbb Q(0.8<X_T\leq1.2)$&0.9487&0.9396&0.9558\\
$q_{.05}$&0.8075&0.7919&0.8161\\
$q_{.50}$&1.0200&1.0190&1.0211\\
$q_{.95}$&1.1183&1.1148&1.1226\\\bottomrule
\end{tabular}\end{table}
\FloatBarrier
\subsection{Statistical calibration and sensitivity}
{The paired projection diagnostic in Appendix D.1 separates the analytic density from its admissible spline approximation. At noise level $3\times10^{-4}$ and rank 120, the GP covers the analytic density on 66.3\% and 73.8\% of the central grid under BS and SSVI, respectively, compared with 70.8\% and 85.8\% for the projected density. At rank 240 the corresponding analytic-density coverages are 93.1\% and 93.2\%, with substantially wider intervals. These are exploratory spatial averages from two independent samples per configuration, except for SSVI at rank 240 where only one chain campaign passes the diagnostic thresholds. At fixed rank 120, lowering the data noise to $10^{-4}$ reduces the analytic-density coverages to 51.0\% and 52.1\%. The projection comparison indicates the importance of representation error, without isolating its causal contribution since the observations still come from the analytic prices. Appendix D.3 further shows that the equal-MAP settings $(2a,s_o)$ and $(a,s_o/2)$ yield coverages of 67.2\% versus 47.2\% under BS, and 75.6\% versus 53.7\% under SSVI, averaged over six independent realizations. The resulting conditional uncertainty depends on covariance scaling even at a fixed point estimate.}

{In the paired synthetic comparison of Appendix B.1, the roughness-spline bootstrap attains higher spatial density coverage than the GP in both generators, with wider intervals. Appendix D.1 evaluates the trade-off using the interval score as well as coverage. These comparisons provide no general evidence of superiority of the Gaussian intervals over bootstrap intervals and do not establish nominal frequentist coverage. The representation and covariance sensitivities remain important even when the chains pass the computational diagnostics.}

\FloatBarrier
\Needspace{6\baselineskip}
\section{Discussion and conclusion}
{Tensor-product cubic B-splines extend finite-dimensional price-based Gaussian regression to continuous risk-neutral densities under linear sufficient conditions for no-arbitrage. Exact collocation provides an approximation of a prescribed financially conditioned Gaussian law on uniform meshes. Energy restriction need not converge to the same unconditioned law. The distinction matters when a covariance model is used to quantify uncertainty, not merely to interpolate prices.}

{The synthetic comparisons demonstrate the representation advantage of cubic splines over hats for CDF recovery and the benefit of nonparametric flexibility under the specific lognormal-mixture misspecification. On the SPX subsample, the relative price-prediction performance of the two bases depends on dimension, and the matched-space deterministic spline remains competitive. These findings concern the selected maturities and strikes rather than the entire SPX surface. The conditional Gaussian law provides a coherent mechanism for propagating uncertainty to density and distribution functionals; reliable statistical calibration of the resulting intervals is not guaranteed. In particular, refinement can amplify observation noise, and covariance scaling can change posterior uncertainty even at an unchanged MAP. Our convergence theorem is not a statistical consistency result. A larger synchronized market study, inference accounting for hyperparameter uncertainty and validation-based adaptive knot selection are natural extensions. Knot insertion preserves the represented spline and its coefficient feasibility under compatible boundary conditions \citep{deboor2001}, but a reduction of the finite-dimensional objective alone does not establish a reduction of the density estimation error.}

\appendix

\section{Proof of the uniform-mesh convergence statement}
{
We develop the proof in three steps. First we establish localization of the inverse collocation matrices. We then derive weighted consistency for the calendar and curvature coefficients, including those approaching the strike endpoints. Finally we use these estimates to prove convergence of the conditioning events. All constants in the deterministic estimates below may depend on the fixed rectangle but not on the mesh widths.

\subsection*{Localization of the collocation inverse}
Consider a univariate open uniform cubic knot vector $u$, with mesh width $h$, and Greville sites $x_i=(u_{i+1}+u_{i+2}+u_{i+3})/3$. Let $Q_h$ denote the collocation matrix, with rows at prescribed boundary coefficients replaced by identity rows. Without the replacements, the entries are $N_j(x_i)$. The nonnegative entries sum to one in every row. At a sufficiently fine mesh the diagonal values, starting from the left endpoint, are $1,61/108,7/12,2/3$, with the value $2/3$ continuing throughout the interior and the reflected values near the right endpoint. For example, in units of $h$, the first off-endpoint Greville site is $1/3$ and the nonzero row entries are $8/27,61/108,43/324,1/162$, as obtained by the cubic Cox--de Boor recursion \citep{deboor2001}. At the next site $1$ the entries are $1/4,7/12,1/6$. The interior row consists of $1/6,2/3,1/6$. Identity rows therefore leave the lower bound $61/108$ for the diagonal intact. These row evaluations also show a uniformly bounded bandwidth $p$.

Writing $Q_h=D(I+E)$, with $D=\operatorname{diag}(Q_h)$, gives $\|E\|_\infty\leq47/61=:\vartheta<1$ and $\|D^{-1}\|_\infty\leq108/61$. In particular $Q_h$ is invertible. In the expansion
\[
 Q_h^{-1}=\sum_{n\geq0}(-E)^n D^{-1},
\]
entry $(i,j)$ vanishes in every summand with $np<|i-j|$. Summing the remaining geometric series yields the following localization bound, in line with the general inverse-band-matrix estimates of \citet{demko1977}.
}
\begin{equation}
 |(Q_h^{-1})_{ij}|\leq C\rho^{|i-j|},\qquad 0<\rho<1,
\end{equation}
{
where one may take $\rho=\vartheta^{1/p}$ and $C=(108/61)/(1-\vartheta)$. This argument applies both to the full temporal collocation matrix and to the strike matrix with fixed-coefficient rows. The derivative coefficient matrix of order $r$ is a product of $r$ first-difference matrices, each with a fixed bandwidth and entries bounded by $C/h$ (all nonzero denominators are at least $h$). Thus its composition with $Q_h^{-1}$ has entries bounded by $Ch^{-r}\rho^{|i-j|}$ after absorbing the bounded index shifts into $C$.

For use below, note the elementary summation principle
\[
 \sum_{k\in\mathbb Z}\rho^{|k|}(1+|k|)^q
 \omega(Ch(1+|k|))\longrightarrow0
\]
for any fixed $q\geq0$ and bounded modulus of continuity $\omega$ with $\omega(s)\to0$ as $s\downarrow0$. This follows by dominated convergence for the absolutely summable majorant. It applies uniformly to families of functions sharing a modulus of continuity.

\subsection*{Strike estimates with boundary weights}
For a function $v$ with homogeneous fixed jets, let $c_i(v)$ denote the coefficient obtained by solving the collocation equations on the free sites and setting the boundary coefficients to zero. Write $\omega_i=c_i(w)$, where $w(x)=\kappa x^2(3-x)^3$. We show
}
\begin{equation}
 c\,w(x_i)\leq\omega_i\leq Cw(x_i),\qquad\max_i\left|\frac{c_i(wg)}{\omega_i}-g(x_i)\right|\to0
\end{equation}
{
for free indices and bounded equicontinuous families $g$. Here the first $c$ denotes a positive constant and the inequalities are for sufficiently small $h$.

To prove the first assertion, consider initially sites whose distance to both endpoints is at least a fixed $\epsilon>0$. Compare the right-hand side of the interpolation equations for $w$ with that for the constant polynomial $w(x_i)$. On free rows the difference is $w(x_j)-w(x_i)$, which is bounded by $C h(1+|j-i|)$. On fixed rows the difference is bounded and the row distance from $i$ is at least $\epsilon/(Ch)-C$. By (9) the coefficient difference is $O(h)+O(\rho^{\epsilon/(Ch)})$ uniformly in those sites. The constant polynomial has every coefficient equal to $w(x_i)$, bounded away from zero on this region.

Near zero, use the polynomial $P_0(x)=27\kappa x^2$. The cubic coefficient of $x^2$ is
\[
 \frac{u_{i+1}u_{i+2}+u_{i+1}u_{i+3}+u_{i+2}u_{i+3}}3,
\]
by the polar form of polynomial reproduction. At every free site near zero this is bounded above and below by positive constant multiples of $x_i^2$, since the first two fixed indices are excluded and the nonzero knots are uniformly spaced. More explicitly, the first free triple is $(0,h,2h)$, with coefficient $2h^2/3$ and $x_i=h$; the following triples have all entries positive with ratios bounded independently of $h$. The two left fixed coefficients of $P_0$ vanish. Since $|w(x)-P_0(x)|\leq Cx^3$ on $[0,3]$, and $x_j\leq x_i+Ch(1+|j-i|)$, the localization bound yields
\[
 |c_i(w)-c_i(P_0)|\leq C(x_i+h)^3+C\rho^{(3-x_i)/(Ch)}.
\]
In this display $c_i(P_0)$ means the exact polynomial coefficient, i.e., interpolation with its actual boundary coefficients. The second term accounts for the different fixed coefficients at the remote right boundary. As $x_i\geq h$ on the free sites, the ratio of the first error term to $x_i^2$ is bounded by $Cx_i$, and the remote error divided by $x_i^2$ tends to zero uniformly for $x_i\leq\epsilon$.

Near $3$, compare instead with $P_L(x)=9\kappa(3-x)^3$. Its coefficient is $9\kappa\prod_{r=1}^3(3-u_{i+r})$. At the last free index the three distances are $3h,2h,h$, in reverse order; all free triples in this region have positive distances with bounded ratios. Hence the coefficient is comparable to $(3-x_i)^3$. The three right fixed coefficients of $P_L$ vanish, and $|w(x)-P_L(x)|\leq C(3-x)^4$. The same localization argument gives
\[
 |c_i(w)-c_i(P_L)|\leq C(3-x_i+h)^4+C\rho^{x_i/(Ch)},
\]
where again the polynomial coefficient uses its actual boundary coefficients. The relative error is bounded by $C(3-x_i)+o(1)$ on the right neighbourhood because $3-x_i\geq h$. Taking $\epsilon$ small enough and then $h$ small proves positivity and comparability near both endpoints; the interior argument covers the complement.

For the second assertion of (10), linearity and the homogeneous boundary coefficients give
}
\[
 c_i(wg)-g(x_i)c_i(w)=\sum_{j\ \mathrm{free}}(Q_h^{-1})_{ij}w(x_j)[g(x_j)-g(x_i)].
\]
{
Both distances $x_i$ and $3-x_i$ are bounded below by $h$ at free sites. The ratios $x_j/x_i$ and $(3-x_j)/(3-x_i)$ are thus bounded by $C(1+|j-i|)$; hence $w(x_j)/w(x_i)\leq C(1+|j-i|)^5$. Dividing by $\omega_i$ and using (9), the comparability already proved, and the modulus of continuity of $g$ bounds the absolute error by
\[
 C\sum_{j\ \mathrm{free}}\rho^{|j-i|}(1+|j-i|)^5\omega_g(Ch(1+|j-i|)).
\]
The summation principle proves the second assertion uniformly in $i$ and in the stated families.

For curvature, suppose $v''(x)=(3-x)b(x)$ with $b$ continuous and use the actual endpoint jets in its interpolant, including $v''(3)=0$. Let $d_i(v)$ be its second derivative coefficients and $y_i$ the Greville sites of the reduced linear basis. We prove
}
\begin{equation}
 \max_{y_i<3}\left|\frac{d_i(v)}{3-y_i}-b(y_i)\right|\to0.
\end{equation}
{
Fix $i$ with $y_i<3$, put $d=3-y_i\geq h$, and let $P$ be the unique polynomial with $P(y_i)=v(y_i)$, $P'(y_i)=v'(y_i)$ and $P''(x)=(3-x)b(y_i)$. The residual $e=v-P$ has $e(y_i)=e'(y_i)=0$. For $|x-y_i|\leq s$,
\[
 |e''(x)|\leq(d+s)\omega_b(s),\quad
 |e'(x)|\leq s(d+s)\omega_b(s),\quad
 |e(x)|\leq\tfrac12s^2(d+s)\omega_b(s).
\]
These bounds follow by integrating $e''$ once and twice along the segment from $y_i$ to $x$. At a free interpolation row $j$, one may take $s\leq Ch(1+|j-i|)$ since the Greville grids differ by at most a bounded number of mesh indices. Since $d\geq h$, the value residual is bounded by
\[
 Ch^2d(1+|j-i|)^3\omega_b(Ch(1+|j-i|)).
\]
For a fixed row, the boundary coefficient is a linear combination of endpoint jets. On a uniform cubic mesh the first two coefficients are $v(0)$ and $v(0)+hv'(0)/3$; the last three are $v(3)$, $v(3)-hv'(3)/3$, and $v(3)-hv'(3)+h^2v''(3)/3$. These formulas follow from the first- and second-derivative coefficient matrices, and also hold for $P$. The endpoint residuals therefore satisfy the same bound (the second-derivative residual at 3 is zero). Applying the order-two derivative localization bound to the residual right-hand side gives
\[
 \frac{|d_i(v)-d_i(P)|}{d}\leq
 C\sum_j\rho^{|i-j|}(1+|i-j|)^3\omega_b(Ch(1+|i-j|)).
\]
Here the interpolation of $P$ is exact by cubic polynomial reproduction; its second-derivative coefficients are $d_i(P)=(3-y_i)b(y_i)$ by affine reproduction. The summation principle proves (11). The coefficient at $y_i=3$ vanishes exactly. All estimates are uniform for families sharing a bounded modulus of continuity of $b$.

\subsection*{Tensor interpolation and pathwise convergence}
The univariate Mat\'ern-5/2 spectral density is proportional to $(\lambda^2+\omega^2)^{-3}$ \citep{rasmussen2006}. For $0<\beta<1/2$, its spectral moment of order $4+2\beta$ is finite, since the integrand at infinity is of order $|\omega|^{-2+2\beta}$. By separability the tensor spectral density is a product. For mixed mean-square derivatives with orders $0\leq r,s\leq2$, the increment variance is bounded by $C(|\Delta T|^{2\beta}+|\Delta x|^{2\beta})$, using $|e^{iz}-1|\leq C_\beta|z|^\beta$ and the finite spectral moments in each coordinate. Gaussian moment formulas give a bound of order $\|(\Delta T,\Delta x)\|^{p\beta}$ for every even $p$. Choosing $p\beta>2$ and applying the Kolmogorov continuity theorem in two dimensions gives continuous versions of all these mixed derivatives. The mean-square fundamental theorem of calculus identifies them with the pathwise derivatives: the integrated derivative identities hold in $L^2$ at fixed endpoints, hence almost surely on a countable dense set, and then everywhere by continuity. We use this common version below.

Denote the temporal value and first-derivative coefficient functionals by $J_i$ and $J_i^{(1)}$, respectively. If $\tau_i$ and $\tau_i^{(1)}$ are the corresponding Greville sites, polynomial reproduction and (9) imply for $q\in C^1$
\[
 \max_i|J_i q-q(\tau_i)|\to0,\qquad
 \max_i|J_i^{(1)}q-q'(\tau_i^{(1)})|\to0.
\]
Indeed, for the value functional subtract the constant $q(\tau_i)$, and for the derivative functional subtract the affine Taylor polynomial at $\tau_i^{(1)}$. The affine residual is bounded by $|t-\tau_i^{(1)}|\omega_{q'}(|t-\tau_i^{(1)}|)$; multiplying by the localized $Ch_T^{-1}$ derivative rows and applying the summation principle gives the second assertion. The first follows with $r=0$ and the modulus of $q$. Both estimates are uniform for bounded families with common moduli of the relevant functions and derivatives. In particular, they hold uniformly over $x$ for the continuous mixed derivatives of a fixed sample path.

Tensor collocation can be carried out first in time and then in strike, since the design on free sites is a Kronecker product and the fixed jets of the centred field vanish. The mean $m$ is exactly reproduced. In the calendar derivative coefficients of $C_h$, the centred temporal coefficient function is $w(x)g_{h,i}(x)$, where $g_{h,i}(x)=aJ_i^{(1)}Z(\cdot,x)$. The preceding temporal estimate shows that $g_{h,i}$ converges uniformly, over all rows and strikes, to $aZ_T(\tau_i^{(1)},x)$. These functions have a common asymptotic modulus in strike: their oscillations are bounded by the modulus of $aZ_T$ plus twice the uniform approximation error. The proof of (10), using its summable weights, applies to such families as well. The calendar coefficients divided by $\omega_j$ therefore converge uniformly to $aZ_T(\tau_i^{(1)},x_j)$ at the corresponding sites. Fixed strike columns of the calendar derivative are zero.

For curvature, the temporal value coefficient function is $v_{h,i}(x)=m(x)+aw(x)J_iZ(\cdot,x)$. Differentiation in strike commutes with $J_i$, which is a finite linear combination of evaluations in time. Its normalized curvature is
\[
 b_{h,i}(x)=\frac{m''(x)}{3-x}+a\left(
 \frac{w''(x)}{3-x}J_iZ+\frac{2w'(x)}{3-x}J_i Z_x
 +\frac{w(x)}{3-x}J_iZ_{xx}\right)(x),
\]
with continuous extensions of the deterministic weights at 3. Uniform temporal value convergence for the three mixed derivatives shows that $b_{h,i}$ converges uniformly to $C_{0,xx}(\tau_i,x)/(3-x)$, with the same continuous extension. This family again has a common asymptotic modulus. Applying (11) proves uniform convergence of the normalized curvature coefficients at all nonstructural sites. The last curvature coefficient is zero. These arguments establish the required convergence of the normalized coefficient arrays to the values of the continuous margins
}
\[
 g(T,x)=aZ_T(T,x),\qquad b(T,x)=C_{0,xx}(T,x)/(3-x),
\]
{
where $b$ is extended at $3$. No restriction on the relative rates of the two uniform mesh widths is needed, because the time and strike estimates are uniform in the other coordinate.

To recover the unweighted derivative convergence, multiply the calendar coefficients by their positive weights $\omega_j$ and the curvature coefficients by $3-y_j$. By (10) with the interior constant comparison, $\max_j|\omega_j-w(x_j)|\to0$ (the boundary estimates imply both quantities are small near the endpoints). Structural columns match the zero boundary values of the relevant derivatives. The nonnegative tensor bases form partitions of unity and have support diameters tending to zero. Thus the uniform coefficient error plus the modulus of continuity of each limiting derivative on these supports bounds the corresponding function error. It follows that $\|C_{h,T}-C_{0,T}\|_\infty+\|C_{h,xx}-C_{0,xx}\|_\infty\to0$. The fixed right value and slope give
\[
 \|C_{h,x}-C_{0,x}\|_\infty\leq L\|C_{h,xx}-C_{0,xx}\|_\infty,\quad
 \|C_h-C_0\|_\infty\leq\tfrac12L^2\|C_{h,xx}-C_{0,xx}\|_\infty.
\]
This proves the almost sure convergence in the topology of Theorem 1 before imposing the inequalities.
}

\noindent\textbf{Stability of conditioning.} Let $E$ be the separable Banach space of functions with continuous mixed derivatives through order $(2,2)$, equipped with the sum of their uniform norms, and let $S\subset E$ be the closed linear support of $Z$. {The mixed-derivative map embeds $E$ as a closed subspace of a finite product of continuous-function spaces on $\mathcal D$, so $E$ is separable. The continuous version of $Z$ constructed above defines a Gaussian random element there, since the joint evaluations of its derivatives are Gaussian and generate the Borel sigma field.} Write $g_z=a\partial_Tz$ and $b_z=(m+awz)_{xx}/(3-x)$, with the continuous extension at $x=3$. These are continuous affine maps from $E$ to $C(\mathcal D)$. In particular $w,w'$ and $w''$ divided by $3-x$ extend continuously at the right endpoint. Set
\[
 K=\{z\in S:\min_{\mathcal D}g_z\geq0,\ \min_{\mathcal D}b_z\geq0\}.
\]
The shape event is $A=\{Z\in K\}$, since $w>0$ in the strike interior and the normalized margins extend continuously to both endpoints. A strictly feasible element of $S$ is obtained as follows. Extend the stationary separable Matérn field to a larger rectangle and restrict a covariance section centred at $(T_c,x_c)$ with $T_c>T_1$. {This section belongs to the closed support $S$. To see this directly, let $Z^{\rm ext}$ denote the extended field with the continuous mixed-derivative version described above, and put $k_c=\E[Z\,Z^{\rm ext}(T_c,x_c)]$ as a Bochner expectation in $E$. The expectation exists by Gaussian integrability \citep{bogachev1998}. For each $\ell\in E^*$ vanishing on $S$, $\ell(Z)=0$ almost surely, and hence $\ell(k_c)=0$. Hahn--Banach gives $k_c\in S$. This expectation is precisely the restricted covariance section.} Its temporal derivative is strictly positive throughout $\mathcal D$, because the Matérn correlation decreases strictly with positive separation and the strike correlation is strictly positive. {More explicitly, write $z_*=\alpha k_c$ and let $H=\|a(w k_c)_{xx}/(3-x)\|_\infty$, using the continuous extension. If $0<\alpha<1/[9(1+H)]$, then $b_{z_*}\geq2/9-\alpha H>1/9$. The temporal derivative of $k_c$ is strictly positive, with positive minimum by compactness, so $\min_{\mathcal D}g_{z_*}=a\alpha\min_{\mathcal D}\partial_T k_c>0$.} By continuity there is an open relative neighbourhood of $z_*$ contained in $K$. The support property \citep{vandervaart2008} gives $\Pp(A)>0$.
\begin{lemma}[Gaussian boundary nullity]
Let $X$ be a centred Gaussian random element in a separable Banach space with closed linear support $S$. If a closed convex set $K\subset S$ has nonempty relative interior, then $\Pp(X\in\partial_SK)=0$.
\end{lemma}
\begin{proof}
The range of the covariance operator $Q:S^*\to S$, $Q\ell=\E[X\ell(X)]$, is dense in $S$. Indeed, a continuous linear functional vanishing on that range has variance zero under $X$ and therefore vanishes on its support; Hahn--Banach yields the density. Choose a countable dense subset of nonzero directions $d_j=Q\ell_j$ of this range (the trivial zero-dimensional case is immediate). Then $s_j^2=\Var(\ell_j(X))>0$ and
\[
 X=R_j+\alpha_jd_j,\qquad \alpha_j=\ell_j(X)/s_j^2,\qquad R_j=X-\alpha_jd_j.
\]
{For any $\ell\in S^*$, $\Cov(\ell_j(X),\ell(X))=\ell(d_j)$ and $\Var(\alpha_j)=1/s_j^2$. Therefore
\[
 \Cov(\alpha_j,\ell(R_j))=\frac{\ell(d_j)}{s_j^2}-\Var(\alpha_j)\ell(d_j)=0.
\]
The pair $(\alpha_j,R_j)$ is jointly Gaussian. The covariance identities imply independence, since the Borel sigma field of the separable Banach space is generated by a countable separating family of continuous linear functionals.} For each boundary point $x$ there is a direction $d_j$ such that $x+d_j\in\mathrm{int}_SK$, by approximating the displacement from $x$ to an interior point using density. {For a line meeting $\mathrm{int}_SK$, the intersection with $K$ is a closed interval (possibly unbounded). Every point in its relative interval interior is in $\mathrm{int}_SK$: given an interior point on the line, express any other nonendpoint point as a strict convex combination of that interior point and a point of $K$ further along the line. Convexity carries a suitably scaled open ball around the interior point to an open ball around the combination. Thus the intersection with the boundary contains at most the two finite endpoints.} For each fixed $j$ the event that $X$ lies on the boundary and its line $X+\R d_j$ meets the interior is measurable (the interior condition is a countable union over rational displacements). Conditional on $R_j$, it has probability zero by the continuous law of $\alpha_j$. Taking the countable union over $j$ proves the assertion.
\end{proof}
Here $K$ is closed and convex, and every feasible zero-margin point belongs to its relative boundary. Indeed, if a margin vanishes at some site for $z\in K$, the affine margin at that site is negative for $z+\epsilon(z-z_*)$ for any $\epsilon>0$. Hence Lemma 1 implies that almost surely either both margins are strictly positive or one is strictly negative somewhere. {In the first case the two minimum margins are positive by compactness, and the uniform errors of the normalized arrays become smaller than half the smaller minimum. Thus all nonstructural rows are strictly positive for sufficiently fine meshes; the structural rows remain zero. In the second case continuity supplies a point in the strike interior where the corresponding derivative is strictly negative, since $w(x)>0$ and $3-x>0$ there. Uniform convergence of the derivative preserves its negative sign eventually. As coefficient feasibility implies nonnegative derivatives everywhere, $A_h$ cannot occur eventually on such a path. Consequently $\mathbf1_{A_h}\to\mathbf1_A$ almost surely.}

Finally, for any bounded continuous functional $\phi$ in the stated uniform derivative topology and fixed observations $y$, let $L_y(c)$ denote the finite Gaussian likelihood with fixed positive-definite observation covariance. Then
\[
 \E[\phi(C_h)\mid A_h,y]=\frac{\E[\phi(C_h)L_y(C_h)\mathbf1_{A_h}]}{\E[L_y(C_h)\mathbf1_{A_h}]}\longrightarrow\frac{\E[\phi(C_0)L_y(C_0)\mathbf1_A]}{\E[L_y(C_0)\mathbf1_A]}.
\]
The convergence follows by dominated convergence, since $L_y$ is bounded, continuous and strictly positive, and the limiting denominator is positive. Setting $L_y=1$ gives the corresponding prior convergence. {This completes the proof of Theorem 1.}

{
\subsection*{The sufficient transfer criterion of Section 4}
Suppose the two cubic priors are coupled with identical coefficient means, and let $\Delta_M$ be the centred Gaussian vector of coefficient differences. Set $s_M^2=\max_k(W_M V_M W_M^\top)_{kk}$, with $V_M=\Cov(\Delta_M)$ and $W_M$ the normalized coefficient maps specified in Section 4. The number $q_M$ of nonstructural rows of $W_M$ is $O(M)$, since each temporal and strike derivative map has at most one row per full coefficient and the ratio of the total to the free dimension is bounded for refined meshes. For any $\epsilon>0$, the Gaussian tail bound and a union bound yield
\[
 \Pp(\|W_M\Delta_M\|_\infty>\epsilon)\leq
 2 q_M\exp\bigl(-\epsilon^2/(2s_M^2)\bigr),
\]
with the right side interpreted as zero when $s_M=0$. The condition $s_M^2\log(2M)\to0$ forces this probability to zero. The boundary weights are uniformly bounded above by (10), so the unnormalized derivative coefficient differences converge to zero in probability. Partition of unity and the common right jets then give convergence in probability of the surface differences in the derivative topology. The preceding strict-margin argument applies in probability, by first restricting to paths whose minimum absolute separating margin exceeds a fixed positive threshold and then letting that threshold tend to zero. Gaussian boundary nullity ensures that the exceptional probabilities vanish. Consequently the indicators of the two feasibility events agree with probability tending to one, and the same bounded likelihood ratio argument yields weak convergence for the coupled energy prior and its conditioned posterior. The union bound alone does not assert almost sure convergence, nor does it verify this sufficient condition on the energy grids used numerically.
}

\FloatBarrier
\setcounter{table}{0}
\setcounter{figure}{0}
\renewcommand{\thetable}{\thesection.\arabic{table}}
\renewcommand{\thefigure}{\thesection.\arabic{figure}}

{
\section{Supplementary robustness diagnostics}
\label{app:robustness}
\subsection{Matched bootstrap and posterior comparison}
To compare posterior and resampling-based uncertainty on the same cubic space, we conduct a separate paired synthetic experiment, retaining the support, the prior in (5), the financial polyhedron in (4) and the BS/SSVI parameters of Section 5. New data are generated on the $12\times50$ grid of $[0.28,1.68]\times[0.42,1.82]$, with independent $N(0,\sigma_o^2)$ errors and $\sigma_o=3\times10^{-4}$. There are six temporal basis functions and 25 strike basis functions (22 uniform strike cells), hence $M=120$ free coordinates. Each method uses the same noisy sample. Evaluation is against analytic truth on the $31\times281$ grid of Section 5. The seeds are 961201 onward for BS and 962201 onward for SSVI. The repetitions correspond to independent realizations of observation noise.

\paragraph{Penalized spline.} We use exactly the roughness functional of Section 6.2, integrated by four-point cellwise Gauss quadrature. The internal validation split is the set of grid indices congruent to zero modulo five. The candidate grid is $\{0,10^{-18},10^{-17},\ldots,10^{-6}\}$. The full price design has numerical rank 84 in the 120 free coordinates; zero penalization is therefore excluded from this QR-based comparison (rank deficiency alone does not rule out a unique constrained optimum). All positive candidates are checked for rank and numerical KKT validity. For the paired bootstrap comparison we restrict selection to valid candidates with $\lambda\geq10^{-12}$ to control computational cost. The best valid validation price RMSE within this restricted grid determines $\widehat\lambda$, held fixed for refitting and bootstrap. The lower bound is a computational restriction on the tuning grid rather than an optimality condition. With $\widehat c$ the fitted spline, we generate
\[
 y_i^{*(b)}=\widehat c(T_i,x_i)+\sigma_o\epsilon_i^{(b)},\qquad
 \epsilon_i^{(b)}\stackrel{\mathrm{iid}}{\sim}N(0,1),\quad b=1,\dots,300.
\]
Each sample is refitted in the same financial polyhedron. We use pointwise 2.5th and 97.5th percentiles of the resulting price, CDF and RND functionals, without bias correction. At least 95\% of bootstrap refits must pass the KKT thresholds of Section 3.2; invalid refits are excluded and counted. The noise variance is known in this experiment. Selection variability of $\widehat\lambda$ is not reproduced.

\paragraph{Gaussian collocation.} The Mat\'ern-5/2 covariance is fitted by the auxiliary untruncated likelihood with the same known noise variance, then held fixed. We apply the exact collocation construction (6) and the directional Gibbs scheme of Section 7.1 with fixed barrier directions, four chains, 500 initial sweeps and 2,000 retained states per chain (every second sweep). A sweep visits all $2M$ directions in random order. We assess rank-normalized $\widehat R$, bulk and tail ESS for free and whitened coefficients and 27 evaluation functionals. The thresholds are those in Section 3.2. We evaluate posterior quantiles and means on an evenly spaced subset of 1,200 pooled states, retaining all states for diagnostics. These are conditional credible intervals, not bootstrap confidence intervals.

\paragraph{Evaluation.} For each data set we compute spatial coverage, mean interval width and RND RMSE of the point and mean estimators, then average over valid paired noise realizations. The independent units are noise realizations, not evaluation grid points.

The paired comparison comprises 12 valid data sets (6 BS and 6 SSVI). Of 3600 attempted bootstrap refits, 3600 pass the numerical checks; 12/12 completed GP campaigns pass the MCMC and constraint checks. Of 156 positive-penalty validation fits, 130 pass the numerical checks. The reported totals refer to the 12 completed data sets.
Among the validated GP campaigns the largest $\widehat R$ is 1.0052, the smallest bulk ESS is 1148, and the smallest tail ESS is 1652.
\begin{table}[!ht]
\centering\small
\caption{Independent paired comparison. Pointwise nominal 95\% interval coverage (percent), RND interval width and RND RMSE. Point estimates are the spline fit or GP MAP; means are the bootstrap or posterior means.}
\begin{tabular}{llrrrrrrr}\toprule
Generator & Method & $n$ & Price & CDF & RND & Width & Point & Mean\\\midrule
BS & Spline bootstrap & 6 & 81.9 & 79.4 & 70.3 & 0.0470 & 0.0309 & 0.0306 \\
BS & GP posterior & 6 & 64.7 & 67.8 & 66.3 & 0.0449 & 0.0342 & 0.0347 \\
SSVI & Spline bootstrap & 6 & 92.4 & 92.3 & 83.8 & 0.0551 & 0.0284 & 0.0271 \\
SSVI & GP posterior & 6 & 70.2 & 78.4 & 75.5 & 0.0467 & 0.0285 & 0.0278 \\
\bottomrule
\end{tabular}
\end{table}
\begin{table}[!ht]
\centering\small
\caption{Mean pointwise interval widths, in normalized coordinates.}
\begin{tabular}{llrrr}\toprule
Generator & Method & Price ($10^{-4}$) & CDF ($10^{-3}$) & RND\\\midrule
BS & Spline bootstrap & 2.649 & 2.984 & 0.0470 \\
BS & GP posterior & 2.538 & 2.775 & 0.0449 \\
SSVI & Spline bootstrap & 2.897 & 3.434 & 0.0551 \\
SSVI & GP posterior & 2.650 & 2.924 & 0.0467 \\
\bottomrule
\end{tabular}
\end{table}
The bootstrap yields higher spatial coverage at the cost of wider intervals; neither method reaches nominal RND coverage. The intervals describe sampling variability of the spline estimator and conditional uncertainty under the Gaussian prior, respectively. The paired experiment, with known noise variance and fixed tuning parameters, does not assess tuning-parameter or discretization uncertainty.

\subsection{Sensitivity to the support and envelope}
We also report an earlier, independent exploratory experiment using the same synthetic generators and noise level, with three noise realizations per generator (seeds 20261129--20261131). It preserves 24 uniform strike cells on $[0,3]$ and adds $\lceil\log_2(L/3)\rceil$ geometrically spaced cells to reach $L>3$. The maturity basis remains fixed at six functions. Define
\[
 g_b(x)=\frac{b}{3}(1-x/b)_+^3,\qquad m_L(x)=\sum_b p_b g_b(x),
 \quad \sum_b p_b=1,\quad\sum_b p_b b=3.
\]
For each additional knot $b>3$, take $p_b=0.15(3/b)^3$; set $p_2=\sum_{b>3}p_b(b-3)$ and $p_3=1-p_2-\sum_{b>3}p_b$. These weights are positive on the tested grids (zero weights are allowed when $L=3$), and $m_L$ satisfies the five endpoint equalities and is exactly representable since each nonzero component endpoint is a knot. The alternative envelope is proportional to $x^2(1+x)^{-2}m_L(x)$, normalized numerically using a dense grid on $[0,3]$. It has the required homogeneous endpoint equalities. All variants use the hyperparameters estimated under the original $L=3$ prior for that data set, not separately retuned parameters. Only the MAP under exact collocation is considered here.
\begin{table}[!ht]
\centering\small
\caption{Mean errors on the central evaluation region in the support-sensitivity experiment. CDF denotes integrated absolute error averaged over maturities. Dimensions vary with the support.}
\begin{tabular}{rlrrrrrrr}\toprule
& & & \multicolumn{3}{c}{BS} & \multicolumn{3}{c}{SSVI}\\
$L$ & Envelope & $M$ & Price$^\dagger$ & CDF$^\ddagger$ & RND & Price$^\dagger$ & CDF$^\ddagger$ & RND\\\midrule
3 & original & 132 & 0.906 & 1.266 & 0.02989 & 0.869 & 1.133 & 0.02596 \\
3 & extended & 132 & 0.881 & 1.207 & 0.02908 & 0.877 & 1.123 & 0.02604 \\
10 & extended & 144 & 0.881 & 1.212 & 0.02917 & 0.876 & 1.130 & 0.02617 \\
20 & extended & 150 & 0.881 & 1.213 & 0.02918 & 0.876 & 1.131 & 0.02619 \\
50 & extended & 162 & 0.882 & 1.215 & 0.02921 & 0.876 & 1.132 & 0.02619 \\
100 & extended & 168 & 0.884 & 1.215 & 0.02920 & 0.878 & 1.133 & 0.02619 \\
\bottomrule
\end{tabular}
\par\footnotesize $^\dagger$ RMSE multiplied by $10^4$; $^\ddagger$ CDF error multiplied by $10^3$.
\end{table}
All 36 MAP fits pass the numerical KKT checks. Central errors vary little with $L$ under this mesh-extension policy, which changes the mean, envelope, mesh and dimension together. The experiment supports retaining $L=3$ for the main synthetic analysis; the effects of these choices on extrapolation, posterior calibration and market estimates remain open. 

}

\FloatBarrier
\setcounter{table}{0}
\setcounter{figure}{0}

\begingroup
\section{Additional multi-expiry market data}\label{app:external-multiexpiry}
\paragraph{Data and scope.} We complement Section 6.1 with two distinct archived captures of SPXW call--put quotes, dated 10 April and 5 October 2026. The April files are labelled 04:31--04:32 EDT, before the US opening, and the October fixture is documented as a delayed Yahoo Finance capture at 16:09--16:10 UTC. The April vendor and the actual quote times are not independently established; the October fixture is a subset of the documented original capture. Neither sample is a certified synchronous closing surface. We restrict both samples to SPXW to avoid mixing AM and PM settlement, and use calendar-day maturities divided by 365 from the labelled capture date. The source files and exact repository commits are listed below. 

\paragraph{Selection and holdouts.} Retain paired strikes with finite, nonnegative bids, positive asks no smaller than bids, and $K/S\in[0.75,1.25]$, where $S$ is the displayed index level (6824.6602 and 7761.75, respectively). For April we select the expiries 1, 8, 15 and 29 May, 18 and 30 June; for October, all five SPXW expiries in the fixture (12 October, 3, 4 and 6 November, 18 December).  From each ordered paired strike set select 32 equally spaced indices (nearest integer, including endpoints). The 30 interior indices are partitioned modulo three; endpoints remain in training. This yields 192 and 160 pairs, respectively, and 180 and 150 held-out OTM prices across three folds. The two members of each test pair are withheld together. For each expiry and fold, estimate $D$ and $F$ using training pairs only by a soft-$L^1$ robust regression of call minus put midpoints on strike, weighted by inverse combined half-spread with a 0.25-point floor. Select the OTM side using the fitted forward, and normalize as in (1).

\paragraph{Matched estimators.} Keep $L=3$, the boundary conditions and the original Mat\'ern-5/2 envelope (5). Each model has six temporal basis functions and 120 free coefficients. Maturity knots are geometric; strike knots are uniform in the training strike range, with three cells on either side. The hat model uses the boundary restrictions in Section 2. All GP variants share an auxiliary untruncated likelihood fitted on training midpoints with a fixed common normalized noise scale equal to the root mean square of training half-spreads (floor $10^{-6}$). Energy uses the tensor product of distinct knots, cell midpoints and Greville sites, with the nugget in (7). The anchor grids depend on the basis. The cubic roughness control uses Section 6.2 with four-point cellwise quadrature, a training-only index-modulo-five validation split and $\lambda\in\{10^{-16},\ldots,10^{-6}\}$. The outer training carry and mesh are held fixed during this inner split. Only candidates satisfying the numerical KKT thresholds are retained. The price design is rank deficient for the October folds because there are only 110 training observations; we do not include an unpenalized QR fit.

\paragraph{Results.} All 30 final fits pass the Section 3.2 KKT thresholds; all six auxiliary optimizations report success. The maximum coefficient-constraint violation, normalized stationarity residual and relative gap are $2.99\times10^{-9}$, $2.72\times10^{-11}$ and $1.30\times10^{-10}$, respectively (rounded upwards). Of 66 spline validation candidates, 39 pass the numerical tests. One April fold selects the lower grid boundary, so the optimal penalty is not established. The largest held-out parity RMSE in October is 26.20 index points, indicating material quote inconsistency; for April it is 1.20 points or less. These diagnostics motivate caution about the absolute level of bid--ask inclusion.

\begin{table}[!ht]\centering\small\caption{Additional multi-expiry market data, $M=120$. Pooled RMSE in SPX points and percentage of held-out OTM prices inside the quoted bid--ask range.}\label{tab:external-multiexpiry}
\begin{tabular}{lrrrr}\toprule
 & \multicolumn{2}{c}{10 Apr. (180)} & \multicolumn{2}{c}{5 Oct. (150)}\\
Method & RMSE & Inside (\%) & RMSE & Inside (\%)\\\midrule
Hat collocation & 1.5669 & 42.78 & 1.2532 & 24.00\\
Hat energy & 1.8280 & 36.11 & 1.2752 & 22.00\\
Cubic collocation & 0.2323 & 90.00 & 0.8597 & 34.00\\
Cubic energy & 0.2135 & 92.78 & 0.8531 & 33.33\\
Roughness spline & 0.2113 & 91.67 & 0.9170 & 40.67\\\bottomrule
\end{tabular}\end{table}

\paragraph{Interpretation.} Table~\ref{tab:external-multiexpiry} shows an improvement of the cubic representation over hats in both matched prior comparisons. The deterministic spline has the lowest RMSE in April; cubic energy has the lowest RMSE in October, whereas the spline has the highest October bid--ask inclusion. Figure~\ref{fig:external-multiexpiry} illustrates the price fits and inferred densities in two slices. The experiment assesses strike interpolation by MAP and penalized spline fits on two retrospective captures with overlapping training folds. Posterior uncertainty, maturity extrapolation, carry sensitivity and performance across market regimes remain to be assessed.

\begin{figure}[!ht]\centering\includegraphics[width=.80\linewidth]{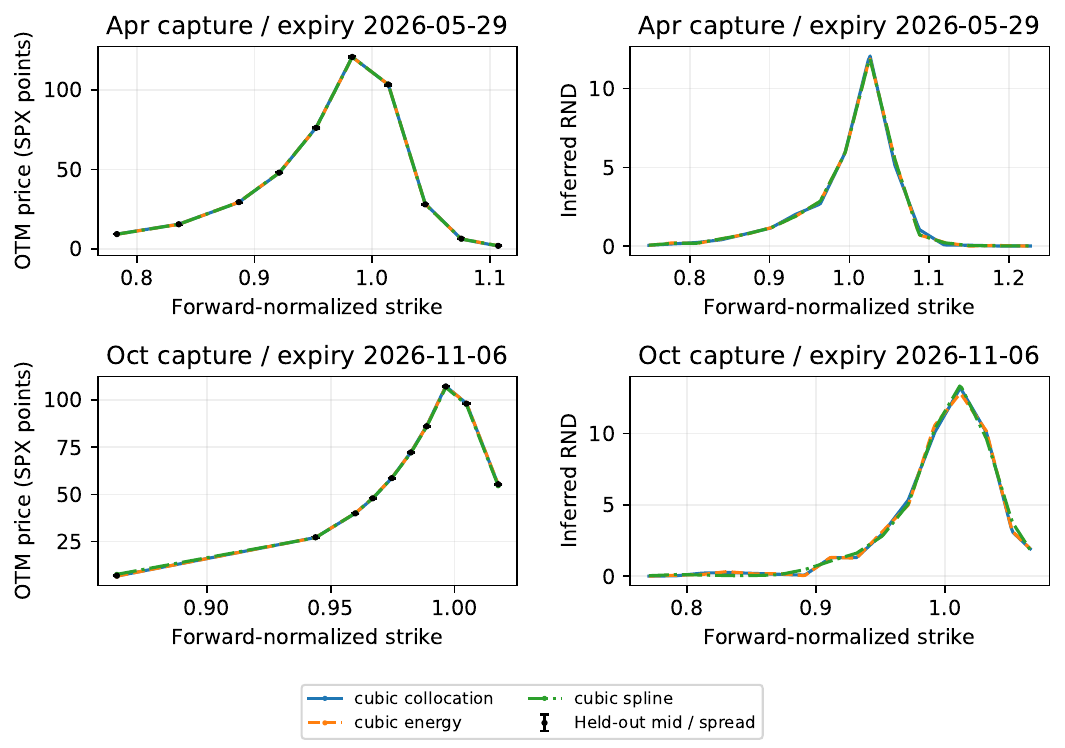}\caption{Two illustrative expiry slices, fold 0 at rank 120. The left panels show held-out OTM midpoints and bid--ask spreads, with predictions connected only as a visual guide. The right panels display inferred densities, not observed market densities.}\label{fig:external-multiexpiry}\end{figure}

\paragraph{Data provenance.} The April data are obtained from the \href{https://github.com/erwannhtl/Project_ML_Finance/blob/e47f1d96ddbb520d9f265a1bb27c7a37f93246fd/spx_quotedata_may_2026.csv}{May} and \href{https://github.com/erwannhtl/Project_ML_Finance/blob/e47f1d96ddbb520d9f265a1bb27c7a37f93246fd/spx_quotedata_june_2026.csv}{June quote files} in the Project ML Finance repository. The October data are obtained from the \href{https://github.com/emiliensabathier/options-lab/blob/51cb5f5563aced40dd56d28cb19ea56d11727df4/tests/fixtures/spx_chain_fixture.csv}{archived SPX quote file} in the options-lab repository. Accessed 1 December 2026. The April vendor and quote synchronization are not independently established. Access to the original quotes is subject to the relevant providers' terms.
\endgroup

\FloatBarrier

\FloatBarrier
\setcounter{table}{0}
\setcounter{figure}{0}
\begingroup
\section{Representation error and posterior calibration}\label{app:calibration}
\subsection{Density projection and paired interval assessment}
Let $f^\star$ be the analytic BS or SSVI density, and let $\mathcal F_M$ be the set of second strike derivatives of splines satisfying the boundary conditions and (4). To separate representation from estimation, we compute the reference projection $f_M^\star$ by minimizing $\|f-f^\star\|_{L^2(\mathcal D)}^2$ over $\mathcal F_M$. In the numerical implementation the integral is replaced by eighth-order cellwise Gauss--Legendre quadrature. The projection is not an estimator based on observed prices. If $\widehat f_M$ is an admissible density estimate, then
\[
 \widehat f_M-f^\star=(\widehat f_M-f_M^\star)+(f_M^\star-f^\star).
\]
For an exact Hilbert-space projection the cross term $2\langle\widehat f_M-f_M^\star,f_M^\star-f^\star\rangle$ in the squared error is nonnegative by the projection variational inequality. The analogous property holds for the numerical quadrature objective, up to optimization tolerance. This is not an orthogonal decomposition in general, nor does the full-domain projection minimize the error restricted to the central evaluation region.

We generate new samples from the analytic prices of Section 5, with independent Gaussian errors of known standard deviation $\sigma_o\in\{10^{-4},3\times10^{-4}\}$. We retain the 600 observation sites, $L=3$, six temporal basis functions and uniform strike meshes with 120 or 240 free coefficients. Two independent noise realizations per generator are paired across the ranks and noise levels by using the same standardized errors (seeds 20261204 and 20261205 for BS, increased by 10000 for SSVI). The amplitude and length scales are estimated once on an independent sample at the larger noise level and then fixed by generator. Thus the diagnostic does not propagate uncertainty in fitted hyperparameters. For $M=120$ we also use the roughness-penalized spline of Appendix B.1, with the penalty selected on the internal validation grid $\{10^{-12},\ldots,10^{-6}\}$ and held fixed during 300 parametric bootstrap refits per sample. There is no bootstrap comparison at $M=240$.

For each sample, the same pointwise central 95\% interval $[l,u]$ is assessed against $f^\star$ and $f_M^\star$ on a $21\times141$ evaluation grid over the central region of Section 5. We report the spatial coverage, mean width and interval score \citep{gneiting2007},
\[
 \operatorname{IS}_{\alpha}(l,u;y)=u-l+\frac{2}{\alpha}(l-y)_++\frac{2}{\alpha}(y-u)_+,\qquad \alpha=0.05.
\]
Scores are averaged over the grid and then over the independent data realizations. The comparison of the two targets is a diagnostic, rather than a causal decomposition of coverage, since the observed prices come from the analytic generator and not from the projected spline.

All 16 MAPs and 2,400 bootstrap refits pass the KKT checks. Four chains with 500 initial sweeps and 2,000 retained draws per chain are used for each GP posterior. The 11 campaigns failing at this first budget are extended once, by 2,000 or 4,000 additional draws per chain at ranks 120 and 240, respectively. Fifteen of the 16 final campaigns meet the thresholds in Section 3.2; the SSVI campaign at $M=240$, $\sigma_o=3\times10^{-4}$, replicate 0, has $\widehat R_{\max}=1.01103$ and is omitted from the validated means. Among validated campaigns the maximum $\widehat R$ is 1.00977 and the minimum bulk and tail ESS are 550 and 650 (rounded conservatively). No coefficient-constraint violation exceeds $10^{-8}$.

\begin{table}[!ht]\centering\small
\caption{Paired calibration diagnostic on the central density grid. Coverage is in percent; width and interval score refer to the analytic-density target. $n$ denotes the number of valid independent samples, not the number of evaluation points.}\label{tab:projection_coverage}
\begin{tabular}{lrrlrrrrr}\toprule
Generator&$M$&$10^4\sigma_o$&Method&$n$&True&Projected&Width&IS\\\midrule
BS&120&3&GP&2&66.3&70.8&0.0452&0.3607\\
BS&120&3&bootstrap&2&75.7&92.6&0.0548&0.2777\\
BS&120&1&GP&2&51.0&64.2&0.0189&0.3977\\
BS&120&1&bootstrap&2&57.5&82.4&0.0222&0.3670\\
BS&240&3&GP&2&93.1&93.5&0.1615&0.1838\\
BS&240&1&GP&2&92.5&94.8&0.0745&0.0872\\
SSVI&120&3&GP&2&73.8&85.8&0.0470&0.2291\\
SSVI&120&3&bootstrap&2&83.2&97.7&0.0524&0.1942\\
SSVI&120&1&GP&2&52.1&80.6&0.0194&0.2992\\
SSVI&120&1&bootstrap&2&59.9&91.4&0.0235&0.2796\\
SSVI&240&3&GP&1&93.2&93.3&0.1616&0.1863\\
SSVI&240&1&GP&2&92.1&92.8&0.0744&0.0914\\
\bottomrule
\end{tabular}
\end{table}

At $M=120$, coverage of the projected density is higher than that of the analytic density in all four GP configurations. The same pattern holds for the bootstrap. Lowering the observation noise narrows the intervals while decreasing the coverage of the analytic density. In particular, the SSVI GP at the lower noise level covers the analytic density on approximately 52\% of the evaluation grid and the projected density on 81\%. Representation error therefore remains material relative to the conditional uncertainty. The shortfall relative to the projection also suggests a role for estimation, regularization and the price discrepancy between the analytic and projected models. The bootstrap has a lower interval score against the analytic density in all four matched configurations, despite wider intervals. Neither method has established nominal frequentist coverage.

At $M=240$, the validated GP campaigns have substantially wider intervals and spatial coverage of the analytic density closer to the nominal level. The two target coverages are much closer, consistent with the improved representational capacity of the spline space. At the larger noise level the density posterior-mean RMSE increases with rank for both generators in the retained samples; the SSVI comparison at this level is based on only one validated sample at rank 240. The lower-noise comparison benefits from refinement. Figure~\ref{fig:projection_bands} illustrates the dependence of interval width and approximation error on rank. These observations are exploratory and do not establish a general optimum for the rank, nor a frequentist coverage guarantee. The experiment has only two independent noise realizations per generator and level, and the evaluation sites are dependent.

\begin{figure}[!ht]\centering
\includegraphics[width=.92\linewidth]{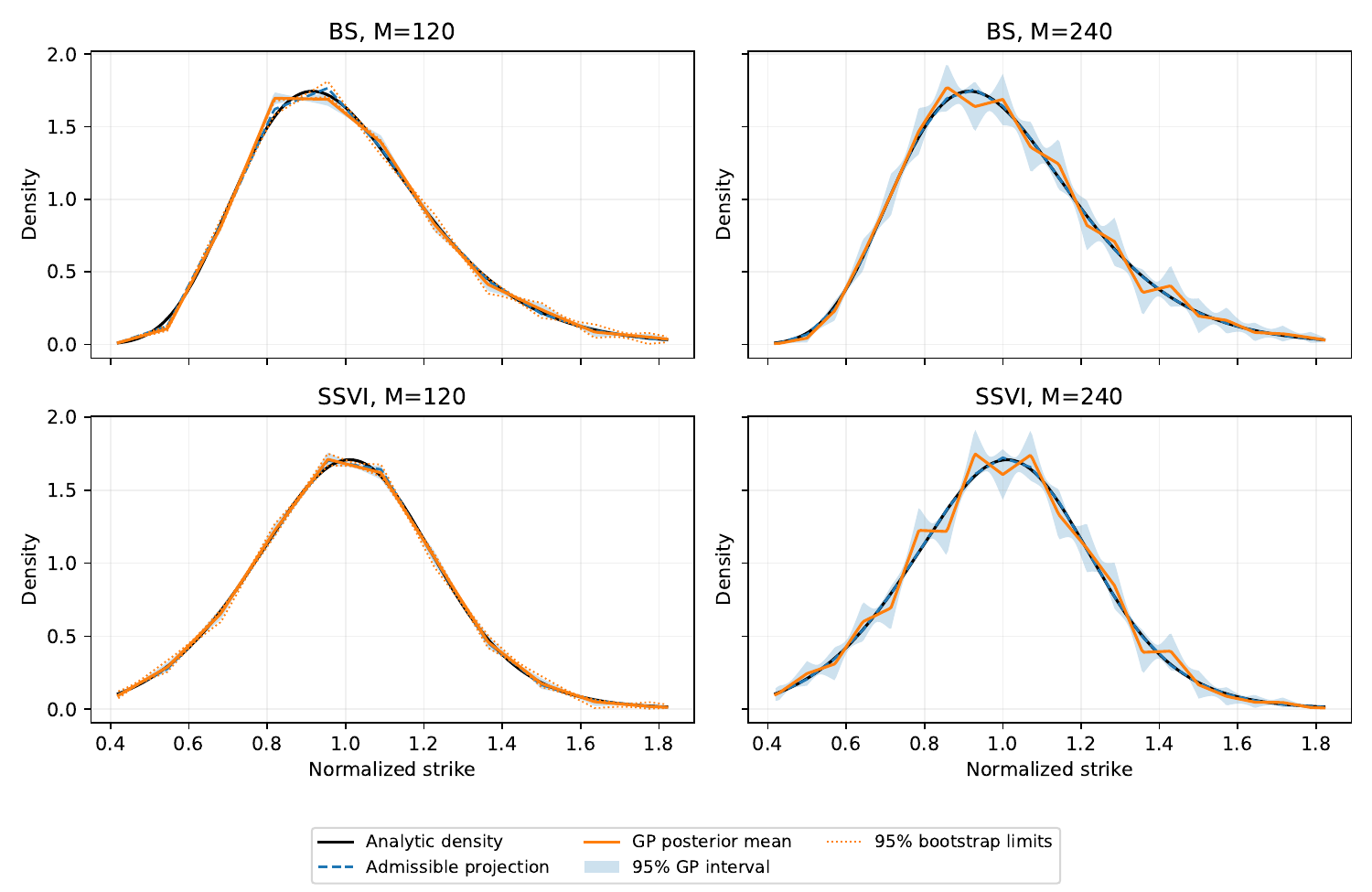}
\caption{Analytic and admissible projected densities, posterior means and marginal intervals at $T=0.98$ for the second noise realization at $\sigma_o=3\times10^{-4}$. The bootstrap limits are shown at $M=120$ only.}\label{fig:projection_bands}
\end{figure}

\FloatBarrier
\subsection{Numerical illustration of the energy-prior variance gap}
We illustrate the mechanism of (8) in a single maturity slice. The strike mesh is uniform, with $J\in\{8,16,32,64,128,256\}$ cells and $\delta=3/(4J)$. The anchor set consists of the free cubic Greville sites, the fixed interior point $x_*=2.83$ and the two last-cell points $3-\delta,3-2\delta$. The Matérn-5/2 strike length scale is 1.5. Let $W$ be the diagonal envelope matrix at these anchors and let $R_*$ have orthonormal rows spanning the orthogonal complement of the columns of $W^{-1}B$. In normalized coordinates the anchor covariance is $S_*=K_Z+\eta W^{-2}$, where $K_Z$ is the correlation matrix of $Z$. Proposition 4 gives the covariance of the normalized energy field at the anchors as
\[
 S_*-S_*R_*^\top(R_*S_*R_*^\top)^{-1}R_*S_*.
\]
The variance ratio is its diagonal entry at $x_*$, since the target variance of $Z(x_*)$ is one. We vary $\eta$ across $10^{-4}$, $\delta^8$, $\delta^{10}$ and zero. The last two choices fall within the regime of (8), with theoretical one-contrast limiting upper bound 0.7566 for this anchor and length scale. The full conditioning includes other contrasts as well. At $J=256$ the ratios for $\delta^{10}$ and zero are 0.6295 and 0.6178. The fixed-nugget calculation gives a different regime, with poorly conditioned contrast covariance on the finest mesh (condition number above $10^{10}$). It is included for illustration, not as a numerical proof of its asymptotic behavior. The experiment concerns the untruncated prior before financial conditioning and does not reproduce the two-dimensional benchmark grids.
\setcounter{figure}{2}
The variance ratios are shown in Figure~\ref{fig:energy_variance} in the main text.

\FloatBarrier
\subsection{Sensitivity to the covariance parameters and the assumed observation noise}\label{app:hyper_sensitivity}
We extend the diagnostic in Appendix D.1 using ten new independent standardized Gaussian error vectors per generator, paired across the two noise levels, ranks and hyperparameter configurations. The observation and evaluation grids, the analytic generators and the collocation construction are unchanged. The reference amplitude and length scales are those of Appendix D.1. At each rank and actual observation noise $\sigma_o\in\{10^{-4},3\times10^{-4}\}$, we multiply one of $a$, $\ell_T$, $\ell_x$ and the assumed noise standard deviation $s_o$ by either $1/2$ or $2$, holding the remaining parameters fixed. The reference has $s_o=\sigma_o$. This yields 720 MAP fits, all satisfying the KKT criteria. Each configuration uses ten error vectors; the 720 fits are not independent experiments. The covariance parameters are neither retuned nor selected using the analytic density.

\begin{table}[!ht]\centering\small
\caption{Sensitivity of central RND RMSE to strike length scale, reported as the mean and sample standard deviation over ten paired realizations. The noise column refers to the actual data-generating standard deviation.}\label{tab:hyper_strike}
\begin{tabular}{lrrccc}\toprule
Generator&$M$&$10^4\sigma_o$&Reference&$\ell_x/2$&$2\ell_x$\\\midrule
BS&120&3&0.0353 $\pm$ 0.0015&0.0322 $\pm$ 0.0016&0.0466 $\pm$ 0.0012\\
BS&120&1&0.0290 $\pm$ 0.0003&0.0280 $\pm$ 0.0003&0.0361 $\pm$ 0.0005\\
BS&240&3&0.0526 $\pm$ 0.0093&0.0686 $\pm$ 0.0121&0.0419 $\pm$ 0.0019\\
BS&240&1&0.0238 $\pm$ 0.0039&0.0287 $\pm$ 0.0040&0.0283 $\pm$ 0.0015\\
SSVI&120&3&0.0292 $\pm$ 0.0009&0.0292 $\pm$ 0.0015&0.0373 $\pm$ 0.0018\\
SSVI&120&1&0.0249 $\pm$ 0.0002&0.0249 $\pm$ 0.0003&0.0278 $\pm$ 0.0003\\
SSVI&240&3&0.0446 $\pm$ 0.0093&0.0617 $\pm$ 0.0093&0.0330 $\pm$ 0.0020\\
SSVI&240&1&0.0205 $\pm$ 0.0028&0.0278 $\pm$ 0.0044&0.0196 $\pm$ 0.0018\\
\bottomrule\end{tabular}
\end{table}

Table~\ref{tab:hyper_strike} and Figure~\ref{fig:hyper_map} exhibit a rank-dependent effect of smoothing. At the larger noise level, increasing the strike length scale deteriorates the RND estimate at rank 120, whereas it improves the mean RND RMSE at rank 240 for both generators. At the lower noise level the latter improvement remains for SSVI but not for BS. At the reference parameters, refinement from 120 to 240 improves the mean density RMSE at the lower noise level and deteriorates it at the larger noise level. The other covariance perturbations exhibit the same dependence on the rank and noise level, though with different magnitudes. No common optimum for the covariance parameters is established by this experiment. In particular, a choice minimizing the density error against the analytic truth would not be available on market data.

\begin{figure}[!ht]\centering
\includegraphics[width=.95\linewidth]{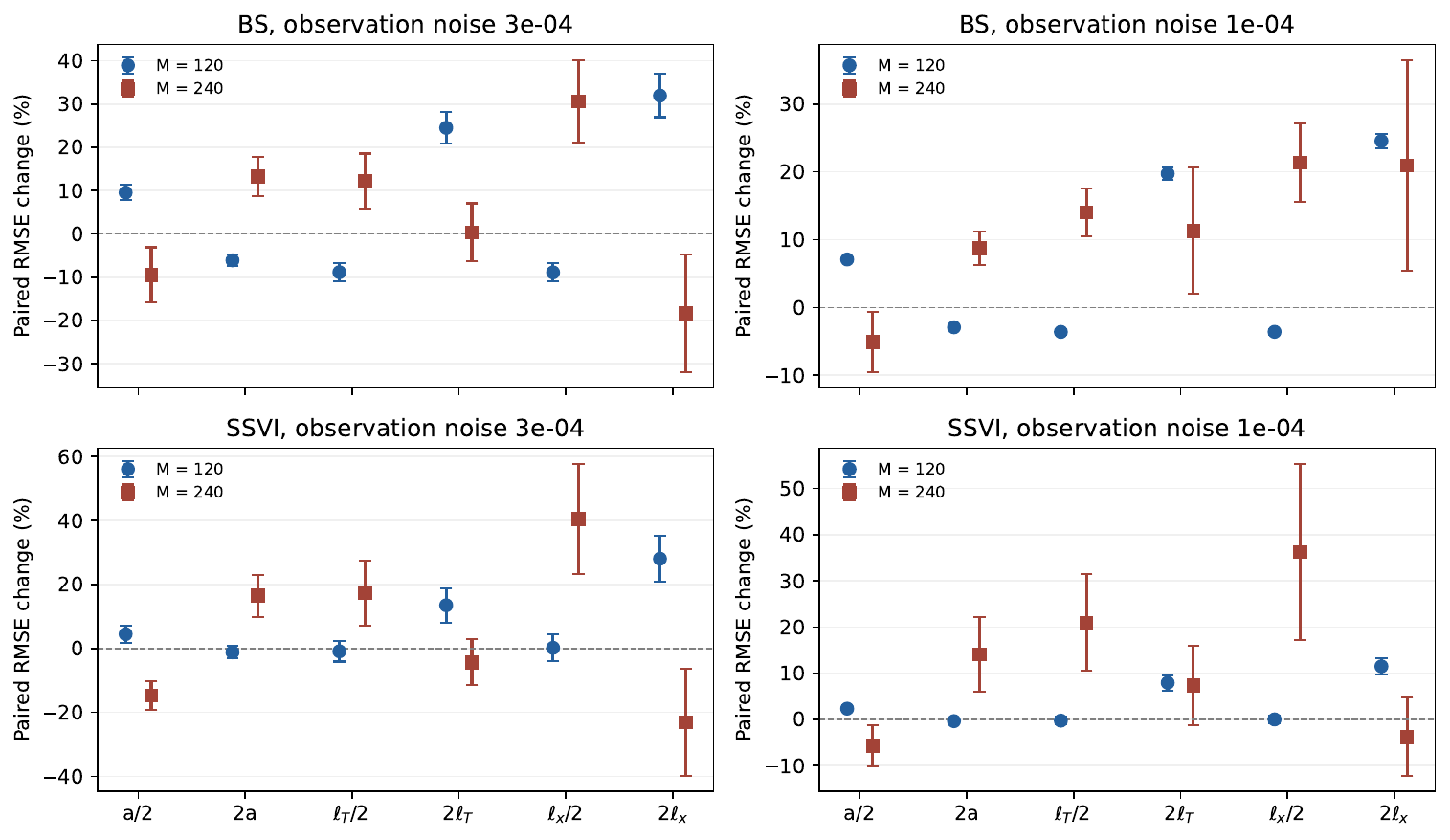}
\caption{Paired relative changes in the RND RMSE under individual covariance perturbations. Markers and error bars denote the sample mean and one sample standard deviation across ten realizations. The reference value is zero; the reciprocal changes of the assumed noise give the same MAPs as the corresponding amplitude changes.}\label{fig:hyper_map}
\end{figure}

To examine the distinction between point estimation and posterior uncertainty in Section 3.2, we retain rank 120 and the actual noise standard deviation $3\times10^{-4}$. On the first six of the ten realizations for each generator, we compare the reference with $(2a,s_o)$ and $(a,s_o/2)$. The last two settings have the same MAP, while the covariance before truncation under the former is four times that under the latter. This comparison changes only the inference model, not the observed prices. For each of the 36 campaigns we use four directional Gibbs chains, with 500 initial sweeps and 2,000 retained draws per chain. Five campaigns require one extension of 4,000 draws per chain; all final campaigns meet the criteria of Section 3.2. Across these campaigns the maximum $\widehat R$ is 1.00964, and the minimum bulk and tail ESS exceed 481 and 613, respectively. The maximum difference of the paired RND MAP RMSEs over the entire 720-fit study, for both reciprocal amplitude--noise pairs, is below $3\times10^{-14}$.

\begin{table}[!ht]\centering\small
\caption{Posterior sensitivity at rank 120. Coverage of the analytic and projected densities (percent) and sample standard deviation of analytic-density coverage (percentage points), mean interval width and interval score against the analytic density. Each row averages six independent data realizations.}\label{tab:hyper_post}
\begin{tabular}{llrrrrrrr}\toprule
Generator&Setting&$n$&True&SD&Projected&Width&IS&MAP RMSE\\\midrule
BS&$(a,s_o)$&6&66.1&2.6&72.0&0.0451&0.3594&0.0353\\
BS&$(2a,s_o)$&6&67.2&2.2&74.7&0.0485&0.3311&0.0333\\
BS&$(a,s_o/2)$&6&47.2&5.1&53.9&0.0258&0.4471&0.0333\\
SSVI&$(a,s_o)$&6&73.7&4.2&86.4&0.0471&0.2337&0.0296\\
SSVI&$(2a,s_o)$&6&75.6&4.5&90.4&0.0510&0.2142&0.0291\\
SSVI&$(a,s_o/2)$&6&53.7&4.1&67.1&0.0272&0.3320&0.0291\\
\bottomrule\end{tabular}
\end{table}

The common MAP does not lead to common credible intervals. In Table~\ref{tab:hyper_post}, the smaller assumed-noise setting yields narrower intervals and substantially lower spatial coverage than the larger-amplitude setting, despite their equal MAP errors. The interval scores also deteriorate under the smaller assumed noise. Figure~\ref{fig:hyper_intervals} illustrates this effect at a representative maturity using the first realization, fixed in advance. For both generators, the coverage of the projected density remains higher than that of the analytic density. The larger-amplitude setting improves the score relative to the reference in this particular study but neither establishes nominal coverage nor provides a data-driven hyperparameter selection rule. The experiment isolates a sensitivity of the conditional law; it is not an assessment of the sampling distribution of the auxiliary maximum-likelihood estimator or a calibration of a fully Bayesian hyperparameter model.

\begin{figure}[!ht]\centering
\includegraphics[width=.96\linewidth]{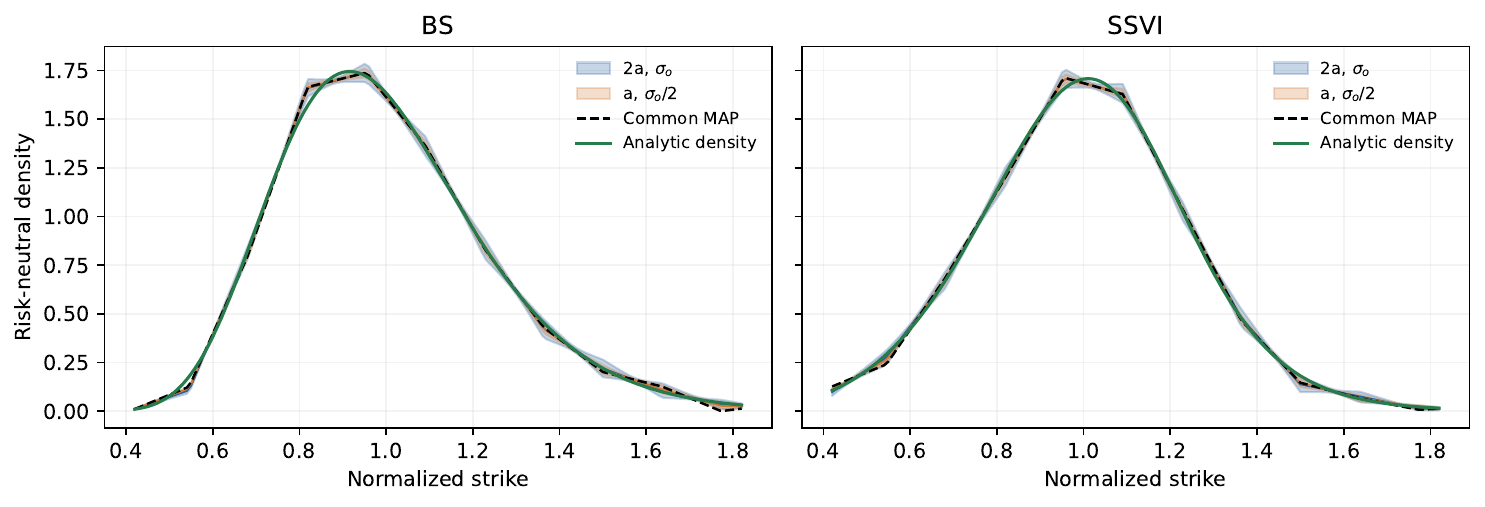}
\caption{Posterior means and pointwise 95\% intervals for the equal-MAP pair at $T=0.98$ and the first new realization. The true data noise is $3\times10^{-4}$ in both fits.}\label{fig:hyper_intervals}
\end{figure}

\endgroup
\FloatBarrier

\setcounter{table}{0}
\setcounter{figure}{0}
\section{Calibration of a parametric SSVI benchmark}\label{app:ssvi_benchmark}
\begingroup
To assess the contribution of the nonparametric representation against a calibrated parametric alternative, we retain the experimental design of Appendix D.3 and fit an SSVI surface to the noisy normalized prices. For the SSVI estimator, we set $\theta_T=\sigma^2T$ and $\varphi(\theta)=\eta/(1+\theta)$ in the parameterization of \citet{gatheral2014}. We estimate $(\sigma,\rho,\eta)$ by least squares on prices, with five deterministic starting points in a bounded parameter domain. The volatility is in $[0.03,1]$, the correlation in $[-0.98,0.98]$, and we parameterize $\eta=3.99r/(1+\sqrt{\rho^2+10^{-10}})$ for $r\in[0,1]$. For positive $\eta$, the derivative of $\theta\varphi(\theta)$ is $\eta/(1+\theta)^2\in[0,\varphi(\theta)]$. The sufficient butterfly conditions follow from
\[
\theta\varphi(\theta)(1+|\rho|)<4,\qquad
\theta\varphi(\theta)^2(1+|\rho|)\leq \frac{\eta^2(1+|\rho|)}4<4.
\]
The limiting case $\eta=0$ is Black--Scholes. These restrictions apply for all positive maturities, not only at the calibration sites.

In addition to the BS and SSVI generators of Section 5, we consider a normalized lognormal mixture with call surface
\[
 c_{\rm mix}(T,x)=0.65c_{\rm BS}(T,x;0.12)+0.35c_{\rm BS}(T,x;0.36).
\]
This is a convex combination of two martingale call surfaces and has analytic distribution functions and densities. It provides a misspecified case for the particular three-parameter SSVI family used here. Indeed, if $\eta>0$, then $w(T,k)/k\to b=\theta_T\varphi(\theta_T)(1+\rho)/2\in(0,2)$ as $k\to\infty$. In the standard SSVI density formula, $d_-/\sqrt{k}\to-(b^{-1/2}+b^{1/2}/2)$ and the density factor converges to $(4-b^2)/16>0$. Consequently $\log f_X(T,e^k)/k$ has a finite limit, whereas the lognormal mixture has Gaussian decay in log-strike. The case $\eta=0$ is a single lognormal distribution.

We use 600 observation sites and ten realizations per generator and noise level $\sigma_o\in\{10^{-4},3\times10^{-4}\}$. For BS and SSVI the observations and fixed covariance parameters are those of Appendix D.3. For the mixture we estimate the auxiliary covariance parameters on an independent noisy sample (seed 20269991). The cubic GP uses exact collocation at ranks 120 and 240. The roughness-penalized spline uses the same space and financial constraints, with an internal index-modulo-five validation split and selection on $\{10^{-12},\ldots,10^{-6}\}$ among numerically valid candidates. With the selected penalty held fixed, the estimator is refitted on all 600 observations. The evaluation grid is the same $21\times141$ central grid as in Appendix D.3. Neither the analytic density nor the analytic test price is used to select the penalty or SSVI parameters. The SSVI family is globally admissible, whereas the splines retain $L=3$; comparisons concern the common central evaluation region.

All 60 SSVI calibrations satisfy the optimizer and sufficient financial checks. All 240 matched spline and GP fits pass the numerical KKT thresholds. Of the 120 deterministic fits, 60 select the lower penalty bound, so the comparison does not establish an optimal penalty over all positive values. The largest scaled projected-gradient residual among the SSVI fits is $1.10\times10^{-5}$; the largest coefficient-constraint violation among the spline-based fits is $2.54\times10^{-12}$. The multistart procedure is numerical and does not certify a global optimum.

The RND errors are reported in Table~\ref{tab:ssvi_bench_rnd} in the main text.
\begin{table}[!ht]\centering\small
\caption{Mean normalized price RMSE at the larger noise level.}\label{tab:ssvi_bench_prices}
\begin{tabular}{llrrrrr}\toprule
Generator & $10^4\sigma_o$ & SSVI & GP 120 & Spline 120 & GP 240 & Spline 240\\\midrule
BS & 3 & \textbf{0.000018} & 0.000109 & 0.000088 & 0.000099 & 0.000090\\
SSVI & 3 & \textbf{0.000017} & 0.000098 & 0.000089 & 0.000103 & 0.000096\\
Mixture & 3 & 0.00194 & 0.000197 & 0.000193 & \textbf{0.000103} & 0.000104\\
\bottomrule\end{tabular}
\end{table}
\begin{table}[!ht]\centering\small
\caption{Mean integrated absolute CDF error on the central strike interval at the larger noise level.}\label{tab:ssvi_bench_cdf}
\begin{tabular}{llrrrrr}\toprule
Generator & $10^4\sigma_o$ & SSVI & GP 120 & Spline 120 & GP 240 & Spline 240\\\midrule
BS & 3 & \textbf{0.000073} & 0.00140 & 0.00122 & 0.00178 & 0.00117\\
SSVI & 3 & \textbf{0.000075} & 0.00121 & 0.00120 & 0.00169 & 0.00137\\
Mixture & 3 & 0.01548 & 0.00302 & 0.00308 & 0.00201 & \textbf{0.00196}\\
\bottomrule\end{tabular}
\end{table}

The calibrated SSVI is substantially more accurate than the spline-based estimators under the correctly specified BS and SSVI generators. Under the mixture, the nonparametric estimators are more accurate, and the rank-240 GP reduces the mean density RMSE relative to the fitted SSVI by 65.2\% at the larger noise level. The rank-120 GP and deterministic spline exhibit similar density errors for the mixture after extending the penalty grid. At rank 240 the deterministic control remains competitive; the improvements relative to the fitted SSVI cannot be attributed to the Gaussian prior alone. These results quantify the advantage of a flexible representation under this specific misspecification, rather than demonstrating dominance over more flexible SSVI variants or over parametric models in general. The experiment compares point estimates and does not assess posterior coverage or hyperparameter uncertainty. Figure~\ref{fig:ssvi_bench_rnd} shows representative density slices from the first replicate.
\begin{figure}[!ht]\centering
\includegraphics[width=.87\linewidth]{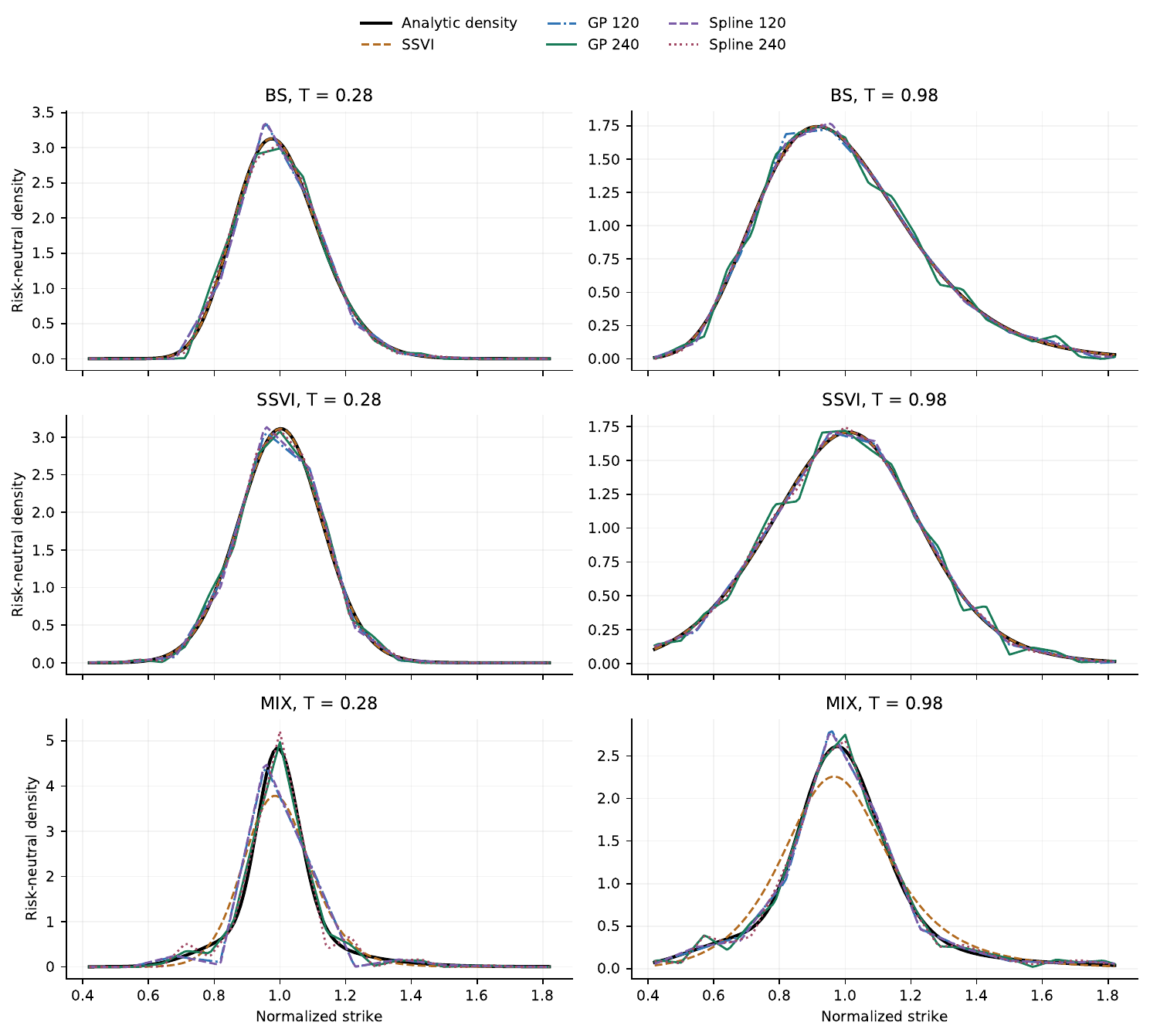}
\caption{Analytic and fitted risk-neutral densities for the three generators at $T=0.28$ and $T=0.98$, first realization, $\sigma_o=3\times10^{-4}$.}\label{fig:ssvi_bench_rnd}
\end{figure}
\endgroup\FloatBarrier


\end{document}